\documentclass[reprint,showpacs,amsmath,amssymb,xcolor=dvipsnames,prl,nobibnotes,superscriptaddress,floatfix]{revtex4-2}
\pdfoutput=1

\usepackage[T1]{fontenc}
\usepackage[pdftex]{graphicx}
\usepackage{bm}
\usepackage{upgreek} 
\usepackage[pdftex,colorlinks=true,citecolor=blue,urlcolor=blue,linkcolor=black]{hyperref}
\usepackage{braket}
\usepackage[dvipsnames]{xcolor}
\usepackage[version-1-compatibility,binary-units,abbreviations=true]{siunitx}
\usepackage{comment}

\usepackage{physics}
\usepackage[normalem]{ulem}
\usepackage{mathrsfs}
\usepackage{xspace}
\usepackage{hyperref}
\usepackage{mathtools}
\usepackage{cancel}
\usepackage{scalerel,stackengine}
\newcommand\pig[1]{\scalerel*[5pt]{\big#1}{%
  \ensurestackMath{\addstackgap[1.5pt]{\big#1}}}}

\newcommand{\oR}{\omega}

\newcommand{\up}{\uparrow}
\newcommand{\dn}{\downarrow}

\newcommand{\kb}{k_B}
\newcommand{\mLi}{m}
\newcommand{\ct}{C_3}
\newcommand{\ctc}{\mathcal{C}_3}

\newcommand{\cts}{C_3^{\sigma}}
\newcommand{\ctwo}{C_2}
\newcommand{\Ima}{\textrm{Im}\,a_3}  

\newcommand{\TFZ}{T_{F,0}}  
\newcommand{\lho}{\ell_\mathrm{ho}}  
\newcommand{\lz}{\ell_z}
\newcommand{\lvdw}{\ell_\mathrm{vdW}}

\newcommand{\uud}{\ensuremath{\uparrow\uparrow\downarrow}}
\newcommand{\ddu}{\ensuremath{\downarrow\downarrow\uparrow}}
\newcommand{\svalue}{1.773} 

\newcommand{\spacetwo}{\mkern 2mu}
\newcommand{\md}{\mathsf{m}}
\newcommand{\rr}{\mathbf{r}}
\newcommand{\RR}{\mathbf{R}}
\newcommand{\rrho}{\bm \rho}

\newcommand{\Oo}{\mathbf{\Omega}}
\newcommand{\Nr}{\mathcal{N}}
\newcommand{\Er}{\mathcal{E}}
\newcommand{\Vr}{\mathcal{V}}
\definecolor{uc_blue}{HTML}{3891a6}
\definecolor{uc_red}{HTML}{c61a27}

\definecolor{darkgreen}{rgb}{0.09, 0.55, 0.3}

\makeatletter

\let\RT@orig@frontmatter@footnote\frontmatter@footnote

\def\frontmatter@footnote#1{%
  \RT@firsttrue
  \RT@process@fm{#1}%
}

\newif\ifRT@first

\def\RT@process@fm#1{%
  \RT@process@fm@i#1\RT@end
}

\def\RT@process@fm@i#1#2\RT@end{%
  \ifx#1\@join
    \expandafter\RT@process@join#2\RT@end
  \else
    \ifRT@first
      \RT@firstfalse
    \else
      \comma@space
    \fi
    \RT@orig@frontmatter@footnote{#1#2}%
  \fi
}

\def\RT@process@join#1#2#3\RT@end{%
  \@if@empty{#2}{}{\RT@process@fm{#2}}%
  \@if@empty{#3}{}{\RT@process@fm{#3}}%
}

\makeatother

\begin{document}


\title{The three-body contact of the unitary Fermi gas}

\author{Carl~Heintze}
    \thanks{These authors contributed equally to this work.}
	\affiliation{Physikalisches Institut der Universit\"at Heidelberg, Im Neuenheimer Feld 226, 69120 Heidelberg, Germany}

\author{Maciej~Ga\l ka}
    \thanks{These authors contributed equally to this work.}
    \email{galka@physi.uni-heidelberg.de}
	\affiliation{Physikalisches Institut der Universit\"at Heidelberg, Im Neuenheimer Feld 226, 69120 Heidelberg, Germany}
\author{Kazuki Oi}
\affiliation{Department of Physics, Tohoku University, Sendai 980-8578, Japan}
	\affiliation{Department of Engineering Science, University of Electro-Communications, Chofu, Tokyo 182-8585, Japan}
\author{D. Blume}
	\affiliation{Homer L. Dodge Department of Physics and Astronomy, The University of Oklahoma, 440 W. Brooks Street, Norman, Oklahoma 73019, USA}
\author{Pascal~Naidon}
	\affiliation{Few-Body Systems Physics Laboratory, RIKEN Nishina Centre, RIKEN, Wakō 351-0198, Japan}
\author{Shimpei Endo}
	\affiliation{Department of Engineering Science, University of Electro-Communications, Chofu, Tokyo 182-8585, Japan}
\author{Selim~Jochim}
	\affiliation{Physikalisches Institut der Universit\"at Heidelberg, Im Neuenheimer Feld 226, 69120 Heidelberg, Germany}
\author{Félix~Werner}
\email{werner@lkb.ens.fr}
	\affiliation{Laboratoire Kastler Brossel, 
    \\Collège de France, CNRS, 
    Ecole Normale Supérieure - Université PSL,  Sorbonne Université, 75005 Paris, France}
\author{Philipp~Lunt}
    \email{lunt@physi.uni-heidelberg.de}
	\affiliation{Physikalisches Institut der Universit\"at Heidelberg, Im Neuenheimer Feld 226, 69120 Heidelberg, Germany}

\date{\today }


\begin{abstract}
The unitary Fermi gas is a paradigmatic strongly correlated quantum many-body system which exhibits universal phenomena that emerge across vastly different scales ranging from superconductors to neutron stars. Here, we determine the three-body contact density $\ctc$\ of the unitary Fermi gas, quantifying universal short-range three-body correlations. By measuring the lifetime of a three-particle quantum state we calibrate the non-universal inelastic scattering process, which enables us to extract $\ctc$ from three-body recombination rates in the bulk atomic gas. In the low temperature limit, our data confirm the predicted scaling $\ctc = \xi_3 \, n^{(2s+5)/3}$ as a function of atomic density $n$, with an anomalous exponent $s=1.77(7)$ in agreement with theory. The magnitude $\xi_3 =1.5(2)$ reveals an order-of-magnitude suppression compared to the non-degenerate regime, posing a theoretical puzzle.
\end{abstract}
\maketitle


Correlations provide a powerful framework that connect experimentally accessible observables with theoretical models of strongly interacting quantum many-body systems. Ultracold atomic Fermi gases are a pristine platform to realize such systems in the laboratory under highly controllable settings~\cite{O_Hara_2002, Nascimb_ne_2010Nature, Ku_Science2012,ZwierleinChapterFermiGases2014}.  Their interaction strength is parameterized by the $s$-wave scattering length, which can be tuned via Feshbach resonances~\cite{Chin_2010}. At resonance, where the scattering length diverges, the unitary limit is reached and the inter-particle spacing is the only remaining length scale~\cite{Zwerger2012}. Therefore, the unitary Fermi gas is scale invariant and serves as a model system, \textit{e.g.}, for neutron matter where the interparticle distance is ten billion times smaller~\cite{Neutron-star-EoS_RMP2025}.

In resonant Fermi gases, short-range correlations are characterized by contact parameters, which quantify the number of particles separated by small distances. In particular, two-body short-range correlations are determined by the two-body contact $\ctwo$\,: The mean number of pairs of fermions separated by a distance smaller than~$\epsilon$ is $N_2(\epsilon) \sim \ctwo \, \epsilon/4\pi$ in the limit $\epsilon\to0$~\cite{TAN20082952, TAN20082971}. Beyond this pairwise description, genuine three-body correlations are encoded in the three-body contact $\ct$\,: The number of triplets of nearby fermions is $N_3(\epsilon)\sim \ct \, \epsilon^{2s+2}$ where $s=\svalue$~\cite{Werner_Comptes_Rendus,Petrov2004_PhysRevLett.93.090404,TanScaling}. Here, $N_3(\epsilon)$ is the mean number of triplets of hyperradius $R<\epsilon$, with $R$ defined as the root-mean-square interparticle distance. The non-trivial scaling exponent $s$ originates from the unitary three-fermion problem~\cite{Efimov} and reflects the interplay of strong attractive interactions with fermionic antisymmetry. More formally, the unitary Fermi gas realizes a nonrelativistic conformal field theory, and $s$ determines the scaling dimension of a local three-fermion operator~\cite{nishida_son_cft,hammer_son_unparticle,Orlando_Reffert_large_Q_correl_fct}.

\begin{figure}
    \centering
    \includegraphics{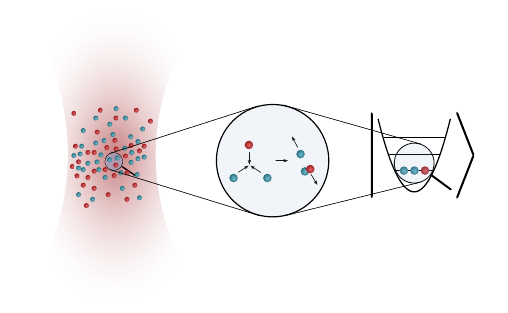}
    \caption{
    \textbf{Measuring the three-body contact of the unitary Fermi gas.} 
    Three-body correlations at short distances are revealed through three-body loss when three atoms in close proximity recombine into a deeply bound molecule and a free atom and escape the trap.  The probability to find three particles close to each other is quantified by the three-body contact $\ct$\,. The loss rate $\gamma_3$ is governed by $\ct$ times a non-universal prefactor which depends on the inelastic scattering process. We determine this prefactor by measuring $\gamma_3$ and computing $C_3$ for three trapped atoms in the motional ground state.
    This allows us to determine $\ct$ for the unitary Fermi gas. 
    }
    \label{fig:sketch} 
\end{figure}

Experimentally, the two-body contact was studied extensively in dilute atomic Fermi gases~\cite{Jin-Stewart_2010_PRL, Vale-Kuhnle_2011_PRL, Vale-Hoinka_2013_PRL, Sagi-Shkedrov_2018_PRL}, and for the homogeneous unitary Fermi gas a weak temperature dependence of $C_2$ was observed~\cite{Carcy_2019_PhysRevLett.122.203401,Mukherjee_2019Phys.Rev.Lett.}. In atomic nuclei, where beyond zero-range interactions are relevant, experimental data is well described by a generalized contact formalism which involves pairs of nucleons with large relative momentum~\cite{Hen_Zonta_2014,WeissPLB2018,Nucl_C_exp_Nature2020,Patsyuk2021}. The importance of third-order correlations was evidenced in systems such as liquid $^3$He~\cite{Schmidt_Kalos_He3_PRL1981} and the electron gas~\cite{Ceperley_ElectronGas_PRB1993}, while in neutron matter three-body forces play a central role~\cite{Neutron-star-EoS_RMP2025} which is directly related to short-range three-body correlations.

In this study, we measure the three-body contact of the unitary Fermi gas and the three-body scaling exponent $s$. The measured three-body contact agrees with the virial expansion in the non-degenerate regime, whereas in the zero-temperature limit, we observe a dramatic reduction by an order of magnitude, which challenges current theoretical understanding and computational approaches.

In order to probe higher-order correlations, quantum gas microscopes with single atom and spin resolution offer a powerful experimental approach~\cite{Gross_Bakr_2021, Boll2016, Bergschneider2018, Koepsell2020, Holten_2022, Brandstetter2025}. In two dimensions, recent experimental advances enabled in-situ measurements of the two-body contact~\cite{Yao_Zwierlein_2025, Daix_Yefsah_2025}, however the short-range behavior of three-body correlations was not resolved~\cite{Daix_Yefsah_2025}, and the unitary Fermi gas requires an extension to three dimensions~\cite{Veit_Pfau_2021,Clement_Mott_g2_g3_2021}. Here instead, we use three-body losses~\cite{Cornell3factorial,GrimmEfimovEvidence,Thomas_Losses_Quasi2D,Naegerl1D3DGamma3,Salomon_UnitaryBoseGas} as a quantitative probe for the three-body contact.  When three fermions come into close proximity on the order of the interaction range, given by the van-der Waals length $\lvdw$, they can scatter inelastically into a deeply bound molecule and a free atom and are eventually lost from the trap. In general,  $C_3$ is the sum of the contributions $C_3^{\uud}$ and $C_3^{\ddu}$ associated with triplets of nearby fermions in spin configuration $\sigma \! = \, \ddu$ or $\uud$\,. Consequently, the three-body loss rate decomposes into 
\begin{equation}
    \gamma_3 \, = \, -  4
    \, s(s+1)  \, \frac{\hbar}{m} \, \pig( C_3^{\uud} \ {\rm Im}\,a_3^{\uud} +  \, C_3^{\ddu} \ {\rm Im}\,a_3^{\ddu} \, \pig)
\label{eq:loss}
\end{equation}
where  $a_3^{\uud}$ and $a_3^{\ddu}$ are the three-body parameters whose imaginary part quantifies the probability to produce a molecule in an inelastic scattering process between three atoms in free space, and $m$ is the atomic mass~\cite{Werner_Comptes_Rendus,Petrov2004_PhysRevLett.93.090404,SI}. Here, $\cts$ are universal quantities determined by the zero-range $N$-body wavefunction. In contrast, the parameters ${\rm Im} \, a_3^{\sigma}$ depend on the inelastic three-body scattering problem with realistic finite-range interactions, whose solution is challenging despite recent progress~\cite{Kokkelmans_Li7_PRL2024}. We overcome this roadblock by measuring the loss rate of a discrete quantum state assembled from exactly three fermions, whose three-body contact we compute with high precision.

In Fig.~\ref{fig:sketch}, we sketch the idea of our experiment. We prepare $^6$Li atoms, with $\lvdw = 1.7\,\text{nm}$, in two different spin states at unitarity in an optical trap. First, to determine ${\rm Im} \, a_3^{ \sigma}$, we measure the loss rate of exactly three fermions in spin configuration $\sigma = \ \uud$ or $\ddu$ in the ground state of the harmonic potential, and calculate their three-body contact by solving the unitary three-body problem. Second, for the bulk unitary Fermi gas, we measure the three-body loss rate, and -- thanks to the values of ${\rm Im} \, a_3^{\sigma}$ -- deduce the universal three-body contact.

\subsection{Three-body system}

\begin{figure}
    \centering
	\includegraphics{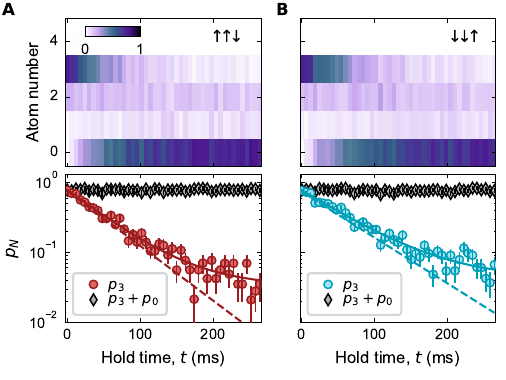}
    \caption{
    {\textbf{Three-body loss of three fermions.} 
    Three fermions with spins $\uparrow \uparrow \downarrow$ (\textbf{A}) or $\downarrow\downarrow\uparrow$ (\textbf{B}) are prepared in the motional ground state of an
    optical potential at unitarity. They are held  for a time $t$, after which the remaining number of atoms is counted. 
    Upper row: The probability $p_N(t)$ to measure $N$ atoms is encoded in the colorshading;  $p_1$ and $p_2$ remain small.
    Lower row: $p_3+p_0$ stays approximately constant, which demonstrates that the loss process is predominantly three-body. Fitting the probability $p_3$ by an exponential decay with an offset (solid lines) yields the three-body loss rates $\gamma_3(\ddu) = \SI{15(1)}{s^{-1}}$ and $\gamma_3(\uud) = \SI{18(1)}{s^{-1}}$. The dashed line excludes the offset to highlight the exponential decay at early times. 
    }
    \label{fig:probability}
    }
\end{figure}

We study a system of three fermions in the configuration $\up\up\dn$ or $\dn\dn\up$, trapped in a cigar-shaped optical tweezer. Here, $\uparrow$ and $\downarrow$ represent  the hyperfine states $\ket{2}$ and $\ket{1}$ of $^6$Li atoms, respectively. We prepare the motional ground state in our optical trap~\cite{Wenz_2013, SI} at weak attractive interactions. We tune the interactions to the unitary limit by ramping the magnetic field to the Feshbach resonance at $\SI{832.2}{G}$~\cite{Zuern_PhysRevLett.110.135301}. Subsequently, we increase the trap frequencies to their final values $\omega_z/2\pi=0.176\,\SI{}{MHz}$ and $\omega_{x,y}/2\pi=1.192\,\SI{}{MHz}$ in the vertical and two horizontal directions, respectively. The corresponding harmonic oscillator lengths $\ell_i =\sqrt{\hbar/m \omega_i}$ are $\lz = \SI{98}{nm}$ and $\ell_{x,y} = \SI{38}{nm}$.

\begin{figure*}
    \centering
    \includegraphics{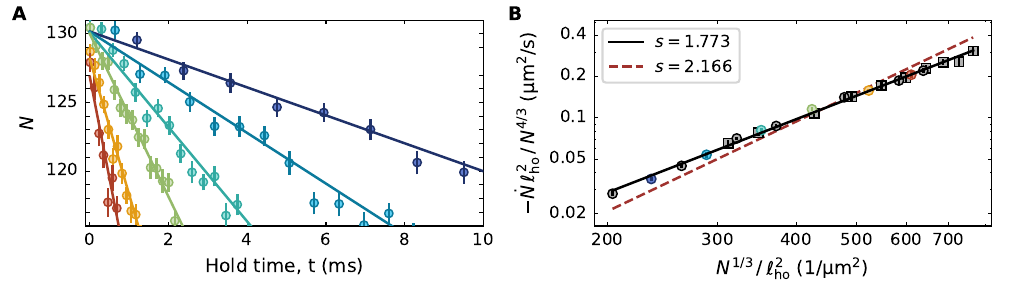}
    \caption{ \textbf{Zero temperature three-body contact density $\xi_3$ of the unitary Fermi gas.} (\textbf{A}) 
    A unitary Fermi gas of about $130$~atoms is prepared at a temperature $T/T_{F,0}=0.06^{+0.02}_{-0.06}$ for various initial densities (encoded in the different colors). We extract the loss rates  $\dot{N}$ and atom numbers $N$ at time $t=0$ from linear fits (solid lines) until the atom number has dropped by $15\,\%$.
    (\textbf{B}) The extracted loss rate $\dot{N}$ times $-\lho^2/N^{4/3}$ plotted as a function of $N^{1/3}/\lho^2$ in logarithmic scale forms a line, in accordance with Eq.~(\ref{eq:atomloss_zeroT_final}). Fitting the slope yields the scaling exponent $s=1.77(7)$,   in agreement with its theoretical value $s=1.773$.
    Fixing $s=1.773$ and fitting the intercept (solid line) yields the dimensionless three-body contact density $\xi_3 = 1.5(2)$. The scaling exponent $s_{\ell=0}=2.166$ (dashed red line) is excluded by the data. Colored symbols are obtained from the data in~\textbf{A} with the corresponding color, while gray symbols are additional data with $N\approx 130$ (circles) and $N\approx 100$ (squares).
    }
    \label{fig:manybody} 
\end{figure*}

The system is held for a variable time $t$ before measuring the remaining number of atoms in the trap.  The binding energy of the produced dimers is large enough for the three-body recombination products to escape from the trap~\cite{SI}. The probability $p_{N}$ of detecting $N$ atoms, obtained from $\SI{200}{}$ repetitions for each hold time, is shown in Fig.~\ref{fig:probability}. In either configuration $\uparrow\uparrow\downarrow$ or $\downarrow\downarrow\uparrow$, we dominantly detect zero or three atoms demonstrating unequivocal three-body loss.

In Fig.~\ref{fig:probability} (bottom row) we show the probability to detect three atoms $p_3$ on a logarithmic scale, revealing exponential decay. We obtain the three-body loss rates $\gamma_3(\uud)= \SI{18(1)}{s^{-1}}$ and $\gamma_3(\ddu) = \SI{15(1)}{s^{-1}}$ for three trapped atoms in the spin configurations $\uud$ and $\ddu$, respectively, by fitting an exponential function including a constant offset; the offset originates from the imperfect fidelity of the RF transfer used during state preparation~\cite{SI}, implying that the system has a small probability to remain in a state with much longer lifetime. Note that $p_3+p_0$ stays roughly constant, highlighting that three-body loss is the dominant process on the experimental time scale.

In order to determine ${\rm Im} \, a_3^{\sigma}$ from the three-body loss rates according to Eq.~(\ref{eq:loss}), we numerically calculate the three-body contact of three fermions at unitarity for our cigar-shaped optical trap. For an isotropic harmonic trap, the unitary three-fermion problem is analytically solvable~\cite{Werner_2006} and the three-body contact is known for all eigenstates~\cite{Werner_Comptes_Rendus}. However, the cigar-shape geometry of our trap breaks the spherical symmetry, which necessitates a numerical approach. Hence, at unitarity we expand the three-particle ground state wavefunction of the cigar-shaped trap in terms of the eigenstates of an isotropic trap and obtain $C_3(N=3) \, \lz^{\,2s+2} = 3.857(2)$~\cite{SI}. By substituting this value and the respective measured loss rates into Eq.~(\ref{eq:loss}), we obtain
\begin{equation}
    \begin{split} 
        {\rm Im}  \, a_3^{\uud} \ &= \ - 
        \SI{3.01(14)e-32}{m^{2s}}
        ,\\
         {\rm Im} \, a_3^{\ddu} \ &=  \ - \SI{2.51(16)e-32}{m^{2s}}.
    \end{split}
    \label{eq:Im_a3_values}
\end{equation} 
As expected, these are on the same order of magnitude as $\lvdw^{\,2s} = \SI{7e-32}{m^{2s}}$.

\subsection{Many-body system}

\noindent In the uniform unitary Fermi gas the three-body contact density, $\ctc=C_3/\mathcal{V}$ with $\mathcal{V}$ the volume, is an intensive quantity. Therefore, at zero temperature where the only relevant length scale is given by the number density $n$, dimensional analysis yields $\ctc = \xi_3 \, n^{(2s+5)/3}$ with $\xi_3$ a dimensionless universal constant determined by many-body physics. Since three atoms are lost per recombination event, we have $\dot{N} = -3\,\gamma_3$, and $C_3^{\uud}=C_3^{\ddu}=C_3/2$ because the gas is unpolarized. Thus Eq.~(\ref{eq:loss}) yields
\begin{equation}
    \dot{n} \, = 12 
    \,  s(s+1) \, \frac{\hbar}{m} \ {\rm Im}\, a_3 \ \xi_3  \,n^{(2s+5)/3},
    \label{eq:density}
\end{equation}
where ${\rm Im}\,  a_3 = {\rm Im}\big(a_3^{\uud} + a_3^{\ddu}\spacetwo\big)/2$ is known from our three-body measurements, see Eq.~(\ref{eq:Im_a3_values}). The relative loss rate $|\dot{n}|/n $ is on the order of the Fermi rate $\epsilon_F/\hbar$ times $(k_F\,\lvdw)^{2s} \ll 1$, implying that the many-body system remains at quasi equilibrium~\cite{Petrov2004_PhysRevLett.93.090404}. On the contrary, the unitary Bose gas exhibits substantial three-body loss~\cite{Jin_Makotyn_2014}, restricting measurements of the three-body contact to the non-degenerate regime~\cite{Hadzibabic_2017}. For fermions, it is necessary to work at high enough densities such that the three-body-loss rate exceeds the heating rate. We achieve this by using a tight harmonic confinement generated by the optical tweezer, with which we reach densities of $\SI{7000}{\micro m^{-3}}$, exceeding the state of the art in homogeneous box potentials by a factor 700~\cite{Pan_2024}.

Applying the local density approximation (LDA) and integrating Eq.~(\ref{eq:density}) over space yields the atom number loss rate at zero temperature
\begin{equation}
        \dot{N} = \xi_3 \ \frac{\hbar}{m} \ \alpha \ 
        {\rm Im} \, a_3 \ 
        \frac{N^{(s+4)/3}}{\lho^{2s+2}}
        \label{eq:atomloss_zeroT_final}
\end{equation}
where $\lho$ is the geometric mean harmonic oscillator length and the numerical prefactor $\alpha \approx \SI{2.93}{}$ stems from the integration~\cite{SI}. This allows us to determine $s$ and $\xi_3$  by measuring atom number loss rates.

In our experiment, we prepare a balanced mixture of around 100 atoms at unitarity in the optical tweezer at temperature $T/T_{F,0}=0.06^{+0.02}_{-0.06}$ expressed in terms of the Fermi temperature at the trap center $T_{F,0}$ (see Fig.~\ref{fig:Temp_Hydro} in \cite{SI}). Subsequently, we adiabatically compress the gas by increasing the trap frequencies to their final values which initiates the loss. We hold the gas for a variable duration $t$, after which we measure the remaining atom number. Averaging over several realizations yields a function $N(t)$, shown in Fig.~\ref{fig:manybody}\textbf{A} for a representative subset of our data (the full data set is in~\cite{SI}), with different colors corresponding to different $\lho$ ranging from 80 to $\SI{160}{\nano\metre}$,
{\it i.e.}, initial peak densities reaching $\SI{7000}{\micro m^{-3}}$. 
We determine the initial atom number loss rate by applying a linear fit until $15\,\%$ of the atoms are lost.

In Fig.~\ref{fig:manybody}\textbf{B}, we first extract the scaling exponent $s$ from our experimental data. According to Eq.~(\ref{eq:atomloss_zeroT_final}), $s$ is the slope of $\ln \big(|\dot{N}| \, \lho^{\,2} / N^{4/3} \big)$ vs. $\ln (N^{1/3}/\lho^{\,2})$, and the corresponding fit yields $s = 1.77(7)$~\footnote{In the molecular BEC regime ($0<a\ll n^{-1/3}$ where $a$ is the scattering length), it was predicted that the rate of relaxation in dimer-dimer collisions by three-atom recombination is $\propto a^{1-2s}$~\cite{Petrov2005_PhysRevA.71.012708}, and loss measurements in this regime obtained $s=1.65\pm0.2$~\cite{JinMoleculeLifetime} and $s=1.45\pm0.4$~\cite{Petrov_JPhysB}.}.  The underlying scaling $\ctc\propto n^{(2s+5)/3}$ follows from the power law $\psi \propto R^{s-2}$ of the $N$-body wavefunction for small hyperradius $R$~\cite{TanScaling}. This power law results from the $SO(2,1)$ symmetry of the unitary three-body problem~\footnote{The $SO(2,1)$ symmetry also holds for the unitary $N$-body problem~\cite{Werner_2006_PhysRevA}, and the associated undamped breathing mode~\cite{Castin_Scaling_2004} was recently observed experimentally~\cite{JiangBreathing_PRL2024, JiangBreathing_PRA2025}.}. A different scaling exponent $s_\ell$ is associated with each angular momentum $\ell$, with $s\equiv  s_1=\svalue$ the smallest and $s_0=2.166$ the second smallest exponent~\cite{Efimov,Werner_2006}. Our determination of $s$ agrees with $s_1$ and excludes $s_0$, confirming that the subleading contribution coming from the $\ell=0$ sector is negligible under our experimental conditions~\cite{SI}. Moreover, our measured $s$ demonstrates intrinsic three-body correlations of the unitary Fermi gas: The three-body correlation function can neither be approximated by same-spin two-body correlations $\langle n_\uparrow n_\uparrow \rangle \langle n_\downarrow \rangle$ or $ \langle n_\downarrow n_\downarrow \rangle \langle n_\uparrow \rangle$, which would yield $s=3$, nor by opposite-spin two-body correlations $ \langle n_\uparrow n_\downarrow \rangle \langle n_\uparrow \rangle $ or $ \langle n_\uparrow n_\downarrow \rangle \langle n_\downarrow \rangle $, which would yield $s=1$ as for the BCS wavefunction~\cite{LeyronasWerner2}.

\begin{figure}
    \centering
    \includegraphics{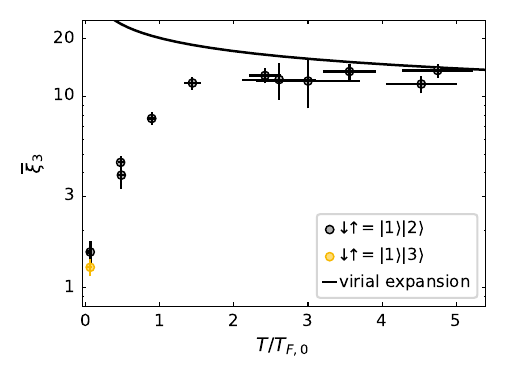}
    \caption{
    \textbf{Temperature dependence and universality of the three-body contact.} 
    The measured trap-averaged adimensionalized three-body contact of the unitary Fermi gas $\bar{\xi}_3$ (see text) increases by an order of magnitude from the zero temperature limit towards the non-degenerate regime, where it agrees with the prediction from high-temperature virial expansion (solid line). 
    Yellow data point: measurement for a different mixture of hyperfine states, confirming the universality of the three-body contact.
       }
    \label{fig:zeta_3 finite T} 
\end{figure}

In order to extract the three-body contact density $\xi _3$, we fix $s$ at its theoretical value $\svalue$ and determine $\xi_3 = \SI{1.5(2)}{}$ from the intercept $\ln(\xi_3\alpha|{\rm Im}\,a_3|\hbar/m)$ of the linear fit in Fig.~\ref{fig:manybody}\textbf{B}, using the value of ${\rm Im}\,a_3$ determined above. To confirm the universality of the three-body contact we measure $\xi_3$ using another combination of hyperfine states ${\downarrow \uparrow \,= \!\ket{1}\!\ket{3}}$. Even though the loss rates differ significantly due to distinct values of the non-universal $\Ima$ parameter (see \cite{SI}), $\xi_3$ is the same for both spin composition within errorbars, as shown in Fig.~\ref{fig:zeta_3 finite T}. Additionally, our measurements for different initial atom numbers and trap geometries do not indicate any significant finite-size or finite-range effects on $\xi_3$~\cite{SI}.

We extend our measurement of the three-body contact to higher temperatures, up to the non-degenerate regime where it is directly comparable to asymptotically exact calculation based on the virial expansion up to third order~\cite{LeyronasWerner2}. At finite temperature, $\xi_3=\ctc/n^{(2s+5)/3}$ becomes a function of $T/T_F$, and Eq.~(\ref{eq:density}) still holds. Using LDA and integrating over position yields an expression identical to Eq.~(\ref{eq:atomloss_zeroT_final}), except that the prefactor $\alpha$ becomes temperature dependent and is determined from the known equation of state of the unitary Fermi gas~\cite{Ku_Science2012}, and $\xi_3$ is replaced by the trap-averaged quantity $\Bar{\xi}_3=\int \xi_3(\rr)n(\rr)^{(2s+5)/3}d^3r / \int n(\rr)^{(2s+5)/3}d^3r $. Both $\alpha$ and $\Bar{\xi}_3$ depend only on $T/T_{F,0}$~\cite{SI}. Note that $\Bar{\xi}_3=\xi_3$ at zero temperature, while in the high-temperature limit $T/\TFZ \equiv T/T_F \to\infty$ the virial expansion yields $\Bar{\xi}_3/\xi_3\to 0.93$.

Experimentally, we use the same protocol as in the zero temperature regime: We determine $\Bar{\xi}_3$ for a given finite temperature $T/\TFZ$ by measuring the initial loss rate of around $100$ atoms at different $\lho$. In Fig.~\ref{fig:zeta_3 finite T}, we show $\Bar{\xi}_3$ as a function of 
reduced temperature $T/\TFZ$ and compare the experimental data to the virial expansion. The finite temperature three-body contact density $\Bar{\xi}_3$ increases by an order of magnitude with respect to the zero temperature value until it aligns with the virial expansion at temperatures $T \gtrsim 3 \,\TFZ$. We expect a similar temperature dependence for the homogemeous gas,  given that $\xi_3$ is close to $\Bar{\xi}_3$ at both low and high temperatures.

This low-temperature suppression occurs mainly well above the superfluid phase transition temperature $T_c/T_{F,0} = 0.17$~\cite{Ku_Science2012}, implying that the two phenomena are not directly linked. The measured temperature dependence also cannot be explained by a toy model where three particles are confined to a hypersphere of radius $\propto  n^{-1/3}$, which yields an enhancement of $\Bar{\xi}_3$ at low temperature instead of the experimentally observed suppression~\cite{SI}. In particular, the suppression with decreasing temperature does not merely follow from the increasing size of the Fermi hole in the same-spin two-body correlation function, since the three-particle toy model captures the Fermi hole widening, but not the suppression of $\bar{\xi}_3$.

\subsection{Outlook}

\noindent Our experiments open a new window onto the strongly correlated nature of the unitary Fermi gas by providing the first measurements of its irreducible three-body correlations. Understanding the strong temperature dependence of the three-body contact and computing its value at zero temperature presents an open challenge for theory. Meeting this challenge may require new developments in quantum Monte Carlo methods to accurately incorporate three-body short-range correlations.

Interestingly, adding a three-body potential to the unitary Fermi gas shifts the free energy at constant $T$ by $2 s(s+1) \, \ct \, \delta a_3 \,\hbar^2/m$, with $\delta a_3$ the shift of the three-body parameter~\cite{Werner_Comptes_Rendus}. This suggests that our measurements of $\ct$ could serve as a benchmark to improve the quantitative description of the effect of three-body forces on the neutron matter equation of state, including finite-temperature effects relevant to neutron star mergers and supernovae~\cite{CarboneSchwenkFiniteT_PRC2019,SchwenkHebelerFiniteT_PRC_2021}.


\vskip .3cm
\noindent {\bf Acknowledgments}
\vskip .05cm
We thank 
Yvan Castin, Jean Dalibard, 
Jeremy Hutson,
Adèle Le Borgne,
Meera Parish
and Dmitry Petrov  
for fruitful discussions, and Ellen Bräutigam for initial contributions to the experiment.

\paragraph*{Funding:}
This work has been supported by the Heidelberg Center for Quantum Dynamics, the DFG Collaborative Research Centre SFB 1225 (ISOQUANT), Germany’s Excellence Strategy EXC2181/1-390900948 (Heidelberg Excellence Cluster STRUCTURES) and the European Union’s Horizon 2020 research and innovation program under grant agreements No.~817482 (PASQuanS),  No.~725636 (ERC QuStA). This work has been partially financed by the Baden-Württemberg Stiftung. 
KO acknowledges support from Graduate
Program on Physics for the Universe (GP-PU) of
Tohoku University. SE acknowledges support from
Matsuo Foundation, JP23H01174 and
JP25K00217. DB acknowledges support by the US
National Science Foundation through grant
number PHY-2409311.
FW acknowledges support from
Agence nationale de la recherche (ANR-21-CE30-0033 and ANR-26-CE47-6756)
and the PSL Major Research Program Q-MAT (ANR-10-IDEX-0001).

\paragraph*{Author Contributions:} 
Experiments were performed by CH, MG and PL, and computations by KO, DB, PN, SE and FW. CH, MG, SJ, FW and PL wrote the manuscript with input from all authors. All authors contributed to the discussion of the results.


\setcounter{figure}{0}
\setcounter{equation}{0}
\renewcommand\theequation{S\arabic{equation}} 
\renewcommand\thefigure{S\arabic{figure}} 
\newcommand{\bea}{\begin{eqnarray}}
\newcommand{\eea}{\end{eqnarray}}
\newcommand{\be}{\begin{equation}}
\newcommand{\ee}{\end{equation}}
\newcommand{\ra}{\rangle}
\newcommand{\la}{\langle}
\renewcommand{\s}{{\sf s}}

\clearpage 

\onecolumngrid

\begin{center}
    {\large \bf Supplementary materials}
\end{center}

\vskip 0.6cm

\twocolumngrid

\section{Link between loss rate and three-body contact}

\subsection{The three atom case}
Let $C_3(\sigma)$ and $\gamma_3(\sigma)$ be the three-body contact and the three-body loss rate of three trapped atoms in the spin configuration $\sigma$ ($\sigma\!=\,\up\up\dn$ or $\dn\dn\up$). For three trapped atoms in the spin configuration $\uud$ ({\it i.e.}, two $\up$ atoms and one $\dn$ atom), the number of $\ddu$ nearby triplets is zero, hence the $\ddu$ three-body contact vanishes, $$C_3^{\ddu}(\uud)=0.$$ Accordingly, the total three-body contact reduces to the contribution from nearby $\uud$ triplets, $C_3(\uud)=C_3^{\uud}(\uud)$\,. Similarly, for three trapped atoms in the spin configuration $\ddu$\,, we have $C_3^{\uud}(\ddu)=0$ and thus $C_3(\ddu)=C_3^{\ddu}(\ddu)$. Moreover, since the zero-range model is invariant under exchanging $\up$ and $\dn$\,, we have $C_3(\uud) = C_3(\ddu)$, so that we can define $$C_3(N=3) \, := \, C_3(\uud) \, = \, C_3(\ddu).$$ In conclusion, for three trapped atoms in the spin configuration $\sigma \! = \, \uud$ or $\ddu$\,, Eq.~(\ref{eq:loss}) reduces to
\begin{equation}
\gamma_3(\sigma) \, = \, -
4 \,s(s+1) \, \frac{\hbar}{m} \ {\rm Im}\,a_3^\sigma \ C_3(N=3)\,.
\label{eq:gamma3=Ima3_C3}
\end{equation}
Inserting our measured values of $\gamma_3(\uud)$ and $\gamma_3(\ddu)$, as well as our computed value of $C_3(N=3)$ given by Eq.~(\ref{eq:C3_N3_val}), we obtain the values of ${\rm Im}\,a_3^{\uud}$ and  ${\rm Im}\,a_3^{\ddu}$ given in Eq.~(\ref{eq:Im_a3_values}) of the main text.

\subsection{Definition of the three-body parameters}
The three-body parameters are defined as follows~\cite{Werner_Comptes_Rendus}.
In short, in free space at zero energy, the three-body wavefunction at large hyperradius $R$ is
${\propto (R^{s-2} - a_3 \, R^{-s-2})}$ where $a_3$ is the three-body parameter. This is analogous to the definition
of the two-body scattering length~$a$
through
the behavior $\propto 1/r - 1/a$ of
the two-body wavefunction at large interparticle distance~$r$.

More precisely, consider three particles with short-range interactions. We restrict to $a=\infty$ for simplicity. The relative positions can be parameterized by the hyperradius $R$ and the hyperangles $\Oo$. Specifically, the hyperradius is defined as the RMS interparticle distance~\footnote{The definition of $R$ used here is the one of Ref.~\cite{Werner_2006}, whereas the definition used in Refs.~\cite{Efimov, Werner_Comptes_Rendus,LeyronasWerner2} includes an additional factor $\sqrt{2}$. Also taking into account the differing notations for spin indices, the quantities defined here are related to the ones in Ref.~\cite{Werner_Comptes_Rendus} by $C_3^{\uud} = 2^{s+1} C_{2,1}$\,, $C_3^{\ddu}=2^{s+1}C_{1,2}$\,, $a_3^{\uud,\md}=a_{2,1}^{(\md)}/2^s$\,, and $a_3^{\ddu,\md}=a_{1,2}^{(\md)}/2^s$.}
\begin{equation}
    R \ = \ \sqrt{\frac{r_{12}^2 + r_{13}^2 + r_{23}^2}{3}},
\end{equation}
and the hyperangles $\Oo$ are five dimensionless variables which parameterize the relative positions divided by~$R$ (see (\ref{eq:def_Oo}) for an explicit expression). For a spin configuration ${\sigma = \, \uud}$ or $\ddu$\,, there is a unique wavefunction $|\Psi_{\sigma,\md}\rangle$ which solves the three-body Schr\"odinger equation in free space at zero energy, with total relative orbital angular momentum quantum numbers $\ell=1$ and $\md\in\{-1,0,1\}$, and whose asymptotic behavior is
\begin{equation}
    ( \langle \rr_1 , \rr_2 , \rr_3 | \otimes \langle \sigma | ) |\Psi_{\sigma,\md}\rangle \ 
    \underset{R\to\infty}{\simeq} \ \left( R^s \, - \, \frac{a_3^{\sigma,\md}}{R^s} \right) \frac{1}{R^2} \ \phi_{\md}(\Oo)
    \label{eq:def_a3}
\end{equation}
in the hyperfine-state configuration $\sigma$, whereas in all hyperfine-state configurations $\sigma'$ non equivalent to $\sigma$ the wavefunction $( \langle \rr_1 , \rr_2 , \rr_3 | \otimes \langle \sigma' | ) |\Psi_{\sigma,\md}\rangle$ is an outgoing or evanescent wave at large $R$. In Eq.~(\ref{eq:def_a3}), $a_3^{\sigma,\md}$ is by definition the three-body parameter, and $\phi_\md(\Oo)$ is a function of the hyperangles $\Oo$ (whose expression is known from the solution of the zero-range model~\cite{Werner_Comptes_Rendus,Werner_2006}).

\subsection{Validity conditions of Equation~(\ref{eq:loss})}

As shown in Ref.~\cite{Werner_Comptes_Rendus}, Eq.~(\ref{eq:loss}) of the main text holds under the following sufficient conditions: {\it (i)} ${\rm Im}\,a_3^{\sigma,\md} \equiv {\rm Im}\,a_3^\sigma$ is independent of the quantum number $\md$; {\it (ii)} the binding energy of the deeply bound dimers is sufficiently large compared to the trap depth, so that the  products of the inelastic three-body collision (the dimer and the third atom) escape from the trap.

Condition~{\it(i)} holds if the three-atom hamiltonian commutes with the total orbital angular momentum $\sum_{j=1}^3 \rr_j \times {\bf p}_j$, {\it i.e.}, if the three-atom problem is invariant under simultaneous rotation of the positions $\rr_1,\rr_2,\rr_3$ of the three atoms, while leaving their spins unchanged. We expect that this holds to a good approximation, since for a pair of $^6$Li atoms, the magnetic dipole-dipole interaction between electronic spins is smaller than the van-der-Waals interaction by a factor $3 a_{dd}r^3/8\lvdw^4 \lesssim 3 a_{dd}/8\lvdw=6\times10^{-4}$, with $a_{dd}$ the dipolar length, for the typical distances $r\lesssim\lvdw$ relevant for the recombination process.

We turn to condition {\it (ii)}. A simple order-of-magnitude estimate is not sufficient to conclude: The van-der-Waals energy scale $\hbar^2/m\lvdw^2=k_B\times\SI{29}{mK}$ is not much larger than our typical trap depths; moreover the third atom can be promoted to one of the upper hyperfine states $\ket{4},\ket{5}$ or $\ket{6}$, in which case the final kinetic energy decreases by $\approx k_B\times\SI{110}{mK}$. We thus carry out a more detailed analysis.

Since the recombination process takes place in a region of size $\sim\lvdw$ where the trapping potential is nearly constant,  we consider that it conserves energy and momentum, neglecting the effect of the trap at this stage. The total kinetic energy of the recombination products is thus $E_{\rm rel}=E_{\rm init} - E_{\rm fin}$, with $E_{\rm init}$ the sum of the hyperfine energies of the three atoms in the initial state, and $E_{\rm fin}$ the sum of the internal energies of the recombination products (including the hyperfine energies of the two atoms constituting the dimer and of the third atom). Since the recombination products have nearly opposite momenta and masses differing by a factor 2, their kinetic energies differ by a factor 2: $E_{\rm rel}/3$ for the dimer and $2E_{\rm rel}/3$ for the third atom.

We evaluate $E_{\rm rel}$ by performing coupled-channel computations of the dimer spectrum, and taking into account the conservation of the magnetic number $M_f$ associated with the total spin of the three atoms along the magnetic field axis. A recombination channel is thus defined by the dimer state, together with the hyperfine states of the three atoms in the initial state, and of the third atom in the final state. For the initial spin configuration $\ket{112}$ (where $M_f=1/2$), we find four recombination channels with $E_{\rm rel}/k_B=\SI{86}{mK}$ and dimer orbital angular momentum $\ell_d=3$; for the initial spin configuration $\ket{221}$ (where $M_f=-1/2$), we find two recombination channels with $E_{\rm rel}/k_B=\SI{93}{mK}$ and $\ell_d=3$
(in all these channels, the final state of the third atom is one of the higher states $\ket{4},\ket{5}$ or $\ket{6}$). For all other channels, $E_{\rm rel}/k_B>\SI{187}{mK}$. We restrict here to $\ell_d\leq26$ (for $\ell_d=27$ we find five channels with $E_{\rm rel}/k_B$ between 100 and $\SI{108}{mK}$, but the corresponding dimers seem unlikely to be formed, since they are behind a large two-body centrifugal barrier of $k_B\times\SI{41}{K}$). We also note that the channels with $E_{\rm rel}<0$ are energetically closed (with $|E_{\rm rel}|/k_B\geq \SI{5}{mK}$).

The atomic trap-depth is $U_0/k_B=\SI{12.5}{mK}$ in our three-atom experiments,
while in our many-atom experiments we used 23 values of $U_0/k_B$ between 1.1 and $\SI{18.5}{mK}$ (corresponding to the 23 gray data points in Fig.~\ref{fig:zeta3_all}B and~C).
In all cases, we have $2E_{\rm rel}/3 > U_0$, so that the third atom escapes from the trap.
For the dimer, the condition for escaping the trap is $E_{\rm rel}/3 > U_{0,d}$, with $U_{0,d}$ the depth of the trap experienced by the dimer.
For dimers that are not too deeply bound, we have 
\begin{equation}
    U_{0,d} \ \leq\  2\,U_0
    \label{eq:U0d}
    \end{equation}
    to a good approximation (see below), so that the dimer escapes provided
$E_{\rm rel}/6>U_0$. This condition is satisfied in our three-atom experiments (where $U_0/k_B=\SI{12.5}{mK}$),
and in 20 out of our 23 many-atom data points
(for which $U_0/k_B \leq \SI{13.0}{mK}$).
For the remaining 3 many-atom data points (the ones with the highest values of $U_0$), there are recombination channels for which the dimer can remain trapped
(6 channels for the two highest values $U_0/k_B=18.5$ and $\SI{16.7}{mK}$,
and 4 channels for the third highest value $U_0/k_B=\SI{14.8}{mK}$).
Excluding these 3 points from the analysis would lead to a negligible change ($\sim1 \%$) of the final value of $\xi_3$.
Moreover, the values of $\xi_3$ obtained from each of these 3 measurements 
(the 3 rightmost gray squares in Fig.~\ref{fig:zeta3_all}B)
do not deviate systematically from the values for lower $U_0$.
That is, the fact that these dimers can remain trapped has a negligible effect on the measured loss rate.

A tentative explanation is that the recombination channels for which the dimer remains trapped only have a small contribution to the total recombination rate. This would be similar to numerical results for $^7{\rm Li}$ (see Fig.~S3 in Ref.~\cite{Kokkelmans_Li7_PRL2024}) which yield a small contribution for channels with $E_{\rm rel}/k_B\lesssim\SI{400}{mK}$ (except for Feshbach dimers, which do not exist for $^6{\rm Li}$ at the $\ket{1}\!\ket{2}$ resonance).
Another tentative explanation is that since dimers are not detectable by our imaging system, the rate equation $\dot{N}=-3\gamma_3$ (with $\gamma_3$ the recombination event rate given by Eq.~(\ref{eq:loss})) remains applicable, with $N$ the number of detected atoms, provided there is only a small probability that the trapped dimer collides with an atom and kicks it out of the trap during the relevant experimental timescale (note that due to its large kinetic energy, the dimer performs large-amplitude oscillations in the trap, spending most of the time in the outer region where atomic density is negligible).

It remains to discuss the validity of Eq.~(\ref{eq:U0d}).
We can express $U_{0,d}/2U_0$ as the sum of two contributions $A_b+A_s$ respectively coming from the bound states and the scattering states of
the interaction potential $V_{ge}$ between a ground state and an electronically excited Li atom.
For the dimer corresponding to the smallest $E_{\rm rel}$, the dimer wavefunction is peaked around $r_m = 25 \,a_0$
(it is among the most weakly bound van-der-Waals dimers, although it is referred to as deeply bound in the context of ultracold gases).
At this distance, $|V_{ge}|\lesssim C_3/r_m^3 = h\times\SI{5}{THz}$
(where $C_3 = 11 \,{\rm a.u.}$~\cite{C3_Hulet}), much smaller than the detuning $\Delta=h\times\SI{165}{THz}$ between the atomic transition and the laser (of respective wavelengths 671 and $\SI{1064}{nm}$). Thus the electronically excited dimers contributing significantly to $A_b$ have binding energies $\ll\Delta$. Moreover, an upper bound on $A_s$ is obtained by replacing the energies of the scattering states by zero (thereby reducing the corresponding detunings). The closure relation satisfied by the bound and scattering states then leads to Eq.~(\ref{eq:U0d}).

\section{Three atom experiment}

\subsection{Preparation of three fermions in their motional ground state at unitarity}

We outline the experimental protocol to prepare three atoms in the motional ground state of an optical tweezer at the unitary limit. We work with $^6$Li atoms in their lowest three hyperfine states, which we label from $\ket{1}$ to $\ket{3}$ according to their energy in ascending order. We use the shorthand notation $\ket{iij}$ for a three-atom state composed of two atoms in state $\ket{i}$ and one atom in state $\ket{j}$. We first describe the preparation of the  $\ket{113}$ ground state at the interspecies Feshbach resonance between $\ket{1}$ and $\ket{3}$, and then the other configurations. The preparation procedure is carried out at the axial trapping frequency $\omega_z/2\pi=3.1\,{\rm kHz}$, and the same aspect ratio $\omega_{x,y}/\omega_z \approx 6.77$ as for the three-body loss measurements of the three-body system.

The protocol starts with the preparation of a spin-imbalanced sample of one atom in state $\ket{1}$ and two atoms in state $\ket{2}$ at around $\SI{30}{G}$, as described in~\cite{Serwane_2011}. We then ramp the magnetic field to $\SI{528}{G}$ where the two hyperfine states are non-interacting. We invert the population with an RF-flip. Subsequently, we ramp the magnetic field to $\SI{680.5}{G}$ and drive the RF-transition from $\ket{2}$ to $\ket{3}$ to reach the $\ket{113}$ ground state on the $a>0$ side of the $\ket{1}\ket{3}$ Feshbach resonance~\cite{Zuern_PhysRevLett.110.135301}.

\begin{figure}
    \centering	\includegraphics{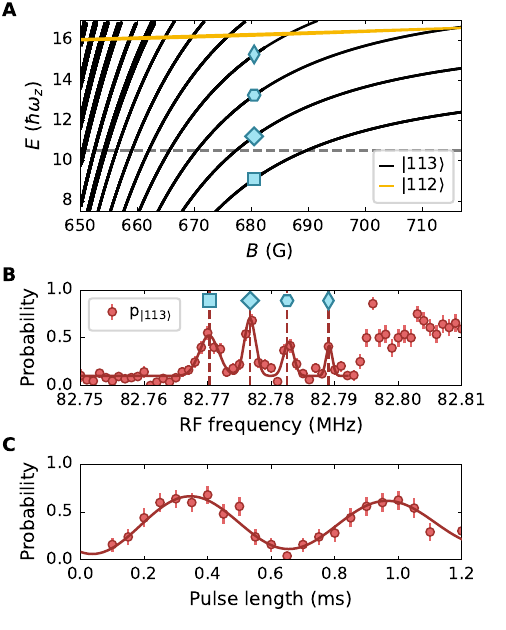}
    \caption{
    {\textbf{Three-body spectrum near unitarity}. (\textbf{A})~Numerically calculated three-body spectrum for 
    the relative motion of two atoms in state $\ket{1}$ and the third atom in state  $\ket{3}$ (black) or $\ket{2}$ (yellow). We apply an RF pulse at $680.5\,\text{G}$ to resolve the four lowest $\ket{113}$ states (blue symbols). 
    (\textbf{B})~By RF-spectroscopy, we resolve the numerically calculated spectrum. Taking into account the free-space RF-transition frequency, the numerical calculation predicts the lowest four $\ket{113}$ states at the red dashed lines. The corresponding states in \textbf{A} are labeled with the corresponding blue symbol. (\textbf{C}) We drive Rabi oscillations to the lowest motional ground state, labeled by the blue square in \textbf{A} and~\textbf{B}. The reduced contrast is caused by imperfections in the detection scheme and not by the state preparation.}  
    \label{fig:rfspectrum}
    }
\end{figure}

In Fig.~\ref{fig:rfspectrum}, we compare the calculated energy spectrum of three particles in the spin configuration $\ket{112}$ or $\ket{113}$ at different magnetic fields (Fig.~\ref{fig:rfspectrum}\textbf{A}) to our experimentally obtained RF-spectrum at $\SI{680.5}{G}$ (Fig.~\ref{fig:rfspectrum}\textbf{B}). 
This comparison to theoretical calculation allows us to confirm that we prepared the motional ground state. Moreover, in Fig.~\ref{fig:rfspectrum}\textbf{C}, we show coherent driving into the lowest motional state on the attractive side of the Feshbach resonance. To prepare the ground state of the unitary three-body body problem in the spin configuration $\ket{113}$, we end the procedure by ramping the magnetic field to the Feshbach resonance between states $\ket{1}$ and $\ket{3}$ at $689.7\,\text{G}$~\cite{Zuern_PhysRevLett.110.135301}.

To prepare the $\ket{112}$ or $\ket{221}$ ground states at unitarity, we start with the $\ket{113}$ ground state at $689.7\,\text{G}$, as described above. We then ramp the magnetic field to $1200\,\text{G}$, where the $\ket{1}\!\ket{2}$ and $\ket{1}\!\ket{3}$ scattering lengths are small, negative, and close to each other, leading to a computed shift of the RF resonance frequency of only $0.03~\hbar \omega_z$ compared to the atomic transition frequency. In this regime we make use of RF pulses to transfer to the $\ket{112}$ or $\ket{221}$ ground state. Finally, we ramp the magnetic field to the $\ket{1}\!\ket{2}$ Feshbach resonance at $\SI{832.2}{G}$.

Finally, to prepare the three-body ground state in the hyperfine configuration $\ket{331}$ we follow an analogous procedure: we start from an imbalanced sample of two atoms in state $\ket{2}$ and one atom in $\ket{3}$, ramp the magnetic field to $\SI{588}{G}$ where the $\ket{2}$$\ket{3}$ scattering length exhibits a zero crossing, invert the populations with an RF-flip, ramp the magnetic field to $\SI{680.5}{G}$, drive the RF-transition from $\ket{2}$ to $\ket{1}$ to reach the $\ket{331}$ ground state, and then ramp the magnetic field to $689.7\,\text{G}$, the Feshbach resonance between states $\ket{1}$ and $\ket{3}$.

The computations of the three-body energies in Fig.~\ref{fig:rfspectrum}\textbf{A} and \textbf{B} are performed for the zero-range model. We also estimate the finite-range corrections to the energies at $B=680.5~{\rm G}$, and find them to be very small under our experimental conditions: The energies in Fig.~\ref{fig:rfspectrum}\textbf{A} (resp. the transition frequencies in Fig.~\ref{fig:rfspectrum}\textbf{B}) are shifted by less than  $0.01\,\hbar\omega_z $ resp. $\SI{30}{Hz}$). The spectrum in Fig.~\ref{fig:rfspectrum} is restricted  to the sector with odd parity along $z$ and even parity along $x$ and $y$. Since magnetic field ramps and the RF transfer are parity conserving, the final interacting state remains in that sector. Our computations show that at the unitary limit, the ground state in that sector coincides with the absolute ground state. Finally we note that for the $\ket{112}$ spectrum, in Fig.~\ref{fig:rfspectrum}{\bf A} we only show  the lowest three-atom branch (highly excited atom-dimer branches are not shown as they do not play any role in the experimental procedure).

\subsection{Determination of ${\rm Im} \,a_3$ for the $\ket{1}\!\ket{3}$ mixture} In order to measure $\xi_3$ for the $\ket{1}\!\ket{3}$ mixture, we need to determine the non-universal parameter ${\rm Im} \,a_3$ for that mixture. We thus measure the loss rate of the three-atom motional ground state at unitarity in states $\ket{113}$ and $\ket{331}$. We prepare these states following the procedure described above and subsequently, we increase the depth of the optical tweezer to its final value. The resulting trap frequencies are $\omega_z/2\pi=0.176\,\SI{}{MHz}$
and $\omega_{x,y}/2\pi=1.192\,\SI{}{MHz}$.

We measure the decay rates  $\gamma_3(\ket{331}) = 125(7)\,\text{s}^{-1}$ and
$\gamma_3(\ket{113}) = 59(3)\,\text{s}^{-1}$.
Using Eqs.~(\ref{eq:gamma3=Ima3_C3}) and (\ref{eq:C3_N3_val}), we deduce
the corresponding  three-body parameters 
\begin{equation}
	\begin{split} 
		{\rm Im} \, a_3^{\ket{331}} \ &=  \ - \SI{2.08(12)e-31}{m^{2s}}
        			,\\
        	{\rm Im}  \, a_3^{\ket{113}} \ &= \ - 
		\SI{0.99(5)e-31}{m^{2s}}.
	\end{split}
	\label{eq:Im_a3_values_13}
\end{equation} 
Remarkably, the decay rates differ by almost a factor of two. They are on the same order of magnitude but significantly larger than the values for the $\ket{1}\!\ket{2}$ mixture, see Eq.~(\ref{eq:Im_a3_values}). The difference between the $\gamma_3(\ket{113})$ and $\gamma_3(\ket{331})$ values shows that they are not determined by $\lvdw$ alone, but also by other microscopic parameters.

\subsection{Single-particle loss}
We measure the loss rate of a single atom trapped in the optical tweezer at the trap frequency $\boldsymbol{\oR} / 2 \pi = (0.176, 1.192, 1.192) \SI{}{MHz}$, the same as in the three particle measurement shown in Fig.~\ref{fig:probability}. Therefore, we prepare a single atom in the hyperfine state $\ket{2}$ in the motional ground state of the optical tweezer using our spilling technique. Subsequently, we increase the optical power to the trap frequencies stated above and wait for a variable hold time $t$. We find that the loss rate equals
\begin{equation}
\gamma_1 = \SI{0.22(1)}{s^{-1}},
\label{eq:gamma1}
\end{equation}
much smaller than the three-body loss rates of three-particles. In addition, we measure the single particle heating rate, {\it i.e.}, the probability of a single atom to leave the ground state after holding in the optical tweezer at the same trapping frequencies as in the loss measurement. We find the single particle heating rate 
\begin{align}
    \gamma_h = \SI{4.1(2)}{s^{-1}},
\end{align}
close to the rate expected from off-resonant scattering $\sim \SI{3.6}{s^{-1}}$. Note that in the three-particle system, deep in the Lamb-Dicke regime $\eta={\frac{2 \pi}{\lambda_{L}}\sqrt{\frac{\hbar}{2 m \omega}}} \ll 1$ the light scattering would excite only the center-of-mass degree-of-freedom in the lowest order in Lamb-Dicke parameter, which does not alter the three-body loss rate. Here, while along the weak axis $\eta \approx 0.4$ is not much smaller than 1, the relative motion excitations are still significantly suppressed, by approximately a factor of 5.

\subsection{Finite-range corrections}
The observation of three-body loss at unitarity on experimentally accessible timescales necessitates a strong confinement. Nevertheless, the atoms need to remain delocalized over lengthscales much larger than the interaction range, so that Eq.~(\ref{eq:loss}) holds up to small finite-range corrections.  To check this, we increase the trap frequencies at fixed aspect ratio, and repeat the three-body loss measurement. The three-body contact then varies according to $\ct = c_3 /\ell_z^{2s+2}$ with $c_3$ a dimensionless constant, see Eq.~(\ref{eq:C3_N3_val}). Thus Eq.~(\ref{eq:loss}) predicts that the three-body loss rate scales as $\gamma_3\propto \omega_z^{s+1}$.

\begin{figure}
    \centering
    \includegraphics{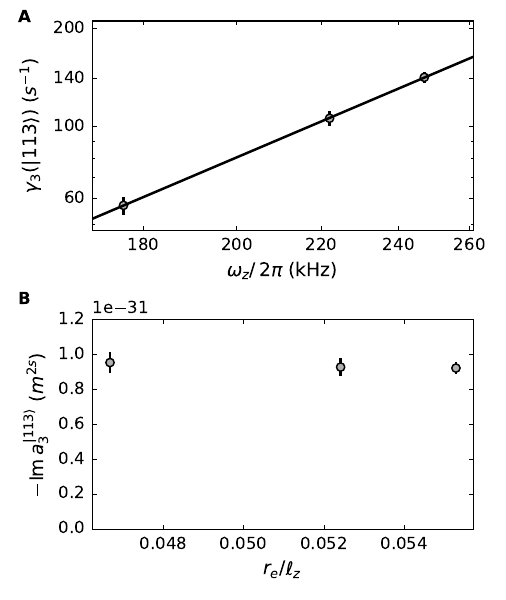}
    \caption{
    \textbf{Finite range corrections in three-atom experiments}. 
   ({\bf A}) Three-body loss rate $\gamma_3(\ket{113})$ as a function of axial trap frequency $\omega_z/2\pi$. A fit $\gamma_3 \propto \omega_z^{s+1}$ (solid line) yields
   $s=\SI{1.67(23)}{}$, in agreement with the theoretical value $s=\svalue$ predicted by Eq.~(\ref{eq:loss}).
   ({\bf B}) Value of ${\rm Im}\,a_3^{\ket{113}}$,
   determined from each data point shown in panel {\bf A},
   plotted as a function of
   the ratio between effective range $r_e$ and harmonic oscillator length $\ell_z$.
    \label{fig:finite_range_sm}}
\end{figure}

In Fig.~\ref{fig:finite_range_sm}{\bf A}, we show the three-body loss rate $\gamma_3(\ket{113})$ as a function of the axial trapping frequency $\omega_z/2\pi$ on a double logarithmic scale. From a fit, we extract $\gamma_3(\ket{113}) \propto \omega^{s+1}$ with $s=1.67(23)$, in agreement with the theoretical value $s=\svalue$, confirming that Eq.~(\ref{eq:loss}) is applicable. To further assess whether range-corrections affect our determination of ${\rm Im} \, a_3$, we evaluate ${\rm Im}\,a_3 = \gamma_3 \, \ell_z^{2s+2} m/[4s(s+1)c_3\hbar]$ for each trap frequency, and plot it as a function of $r_e/\ell_z$ in Fig.~\ref{fig:finite_range_sm}{\bf B}, where $r_e=4.6$ nm is the effective range. No range-dependence is observed within error bars.

As an additional check of the smallness of finite-range corrections, we explicitly compute the leading-order range-correction $\Delta E$ to the ground-state energy in the experimental trapping potential at unitarity.
Our computations with a gaussian interaction potential yield $\Delta E/r_e = 1.95(4)\, \hbar\omega_z/\ell_z$. Since this ratio is universal for a given trapping potential~\cite{WernerCastinRelationsFermions}, we deduce that in our loss-rate measurements at $\ell_z=98$~nm, the energy shift caused by the finite interaction range is $\Delta E \simeq 0.091 \,\hbar\omega_z$, which is a small correction to the computed zero-range value $E = 10.52252(8) \,\hbar\omega_z$. 

\section{Many-body system}

\subsection{Derivation of the three-body loss rate equation at zero temperature}

In order to obtain an atom number loss rate at zero temperature, we start from the rate equation of a unitary gas~\cite{Werner_Comptes_Rendus}, given in Eq.~(\ref{eq:density}) in the main text.
Within LDA, the density of a unitary Fermi gas in a harmonic trap at zero temperature is given by the Thomas-Fermi distribution
\begin{equation}
 n(\rr)
    =   
\frac{8N}{\pi^2R_x R_y R_z}
  \left( 1 - \frac{x^2}{R_x^2} - \frac{y^2}{R_y^2} - \frac{z^2}{R_z^2}
  \right)^{3/2},
\end{equation}
where $R_i=
\xi^{1/4}
\lho (24 N)^{1/6} \omega_\text{ho}/\omega_i$ is the Thomas-Fermi radius, $\omega_\text{ho}=(\omega_x\omega_y\omega_z)^{1/3}$ is the geometric mean trap frequency, $\lho=
\sqrt{\hbar/m\,\omega_\text{ho}}$ 
is the corresponding oscillator length, and 
$\xi\approx0.37$~\cite{Ku_Science2012, Zuern_PhysRevLett.110.135301,Carlson_xi_AFQMC} is the Bertsch parameter. 
Integrating Eq.~(\ref{eq:density}) over $\rr$, we obtain the expression of $\dot{N}$ given in Eq.~(\ref{eq:atomloss_zeroT_final}) of the main text, with the dimensionless constant
\begin{equation}
 \alpha =   \frac{s(s+1) \,2^{s+6}\,3^{(2-s)/3}\,\Gamma(s+7/2)}{\pi^{(8s+11)/6} \,\Gamma(s+5) \, 
\xi^{(s+1)/2}}
\approx 
2.93 \,.
\end{equation}

\subsection{Rate equation at finite temperature}
At finite temperature, we make use of the experimentally determined equation of state of the unitary Fermi gas~\cite{Ku_Science2012} and the 
LDA
to calculate the density profile in the harmonic trap. 
As the homogeneous unitary Fermi gas is scale invariant, 
its equation of state takes the form
\begin{equation}
    n(\mu,T) \, \lambda^3=f_n(u),
    \label{eq:density_univ}
\end{equation}
where $\lambda = \sqrt{2\pi\hbar^2/m k_B T}$ is the thermal de Broglie wavelength, and $f_n$ is a universal function of a single variable $u=\mu/{\kb T}$. Within LDA, the gas is locally homogeneous, so that Eq.~(\ref{eq:density_univ}) holds at each point $\rr$, with the local chemical potential given by $\mu(\rr)=\mu_0-U(\rr)$ in terms of the trapping potential
\begin{equation}
    U(\textbf{r})=\frac{\mLi}{2} \, (\omega_x^2 \, x^2+ \omega_y^2 \, y^2+\omega_z^2 \, z^2)
    \label{eq:U(r)}
\end{equation}
($\mu_0$ being the chemical potential at the trap center). Using $\dot{N}=\int \dot{n}(\rr)d^3r$ and Eq.~(\ref{eq:loss}) of the main text, we obtain
\begin{equation}
        \dot{N}  \ = \  \Bar{\xi}_3 \ \frac{\hbar}{m} \ \alpha \ \Ima \ \frac{N^{\frac{s+4}{3}}}{\lho^{2s+2}}\,,
        \label{eq:loss_finite_T_integrated}
\end{equation}
where $\Bar{\xi}_3$ is defined as in the main text, or equivalently,
\begin{equation}
\Bar{\xi}_3 = \frac{\int_0^\infty \xi_3\!\left( \frac{4}{(9\pi)^{1/3}f_n(u_0-v^2)^{2/3}}\right)
f_n(u_0-v^2)^{(2s+5)/3} \, v^2 dv}{\int_0^\infty  f_n(u_0-v^2)^{(2s+5)/3} \, v^2 dv}
\label{eq:xi3bar_from_xi3}
\end{equation}
and with the prefactor
\begin{equation}
    \alpha =   \frac{3 s(s+1) \int_0^\infty  f_n(u_0-v^2)^{(2s+5)/3} \, v^2 dv}{
    2^{(5s-1)/3}
    \,\pi^{(5s+5)/6} \left[\int_0^\infty  f_n(u_0-v^2) v^2 dv\right]^{(s+4)/3}}.
\end{equation}
Both $\Bar{\xi}_3$ and $\alpha$ depend only on the parameter $u_0=\mu_0/k_B T$, 
or equivalently, on 
$T/T_{F,0}=4\pi/[3\pi^2 f_n(u_0)]^{2/3}$.

\subsection{Non-degenerate regime}
For the homogeneous gas, 
in the non-degenerate limit $T/T_F\to\infty$,
the leading-order asymptotic behavior of the three-body contact is given exactly by the third-order virial expansion
(the lower orders yield a vanishing three-body contact, since they involve at most two particles).
The result is~\cite{LeyronasWerner2}
\begin{equation}
\xi_3\left(\frac{T}{T_F}\right) \ \simeq \
\frac{3^{(4s+7)/6}  \, \pi^{(4s+1)/3} }{ 
2^{2s-2}
\,\Gamma(s+2)}
\ \left(\frac{T_F}{T}\right)^{2-s}\,.
\label{eq:zeta3_virial}
\end{equation}
For the trapped gas,
 to leading order in the non-degenerate limit $T/T_{F,0}\to\infty$,
the equation of state is the one of a two-component Boltzmann gas,
$n\lambda^3=2\,e^{\mu/k_B T}$,
which yields for the trap-averaged three-body contact 
\begin{equation}
\Bar{\xi}_3\left(\frac{T}{T_{F,0}}\right)
\ \simeq \
\frac{\pi^{
(4s+1)/3} \, (2s+5)^{3/2} }{2^{2s-2}
\, 3^{
(11-4s)/6
} \, \Gamma(s+2) } \ \left(\frac{T_{F,0}}{T}\right)^{2-s}\,.
\label{eq:zeta3_tilde_virial}
\end{equation}
We thus see that the functions $\xi_3$ and $\Bar{\xi}_3$ are power laws with the same exponent:
Setting $\tilde{T}:= T/T_F$ for the homogeneous gas and $\tilde{T}:= T/T_{F,0}$ for the trapped gas ({\it i.e.}, comparing a homogeneous gas of density $n$ with a trapped gas of peak density $n$),
the functions $\xi_3(\tilde{T})$ and $\Bar{\xi_3}(\tilde{T})$ are both $\propto 1/\tilde{T}^{\,2-s}$.
Moreover, the prefactors are similar:
\begin{equation}
    \frac{\Bar{\xi}_3(\tilde{T})}{\xi_3(\tilde{T})}
\ \underset{\tilde{T} \, \to \, \infty}{\longrightarrow} \
\left(\frac{\sqrt{2s+5}}{3}\right)^3 = 
0.925.
\end{equation}
This comes from the smallness of the exponent $2-s=0.227$, which implies that $\xi_3$ varies slowly with $T/T_F$, so that for the trapped gas,
the variation of $\xi_3(\rr)$ is small over most of the cloud.

\subsection{Preparation of the many-body sample}

\begin{figure}
    \centering
	\includegraphics{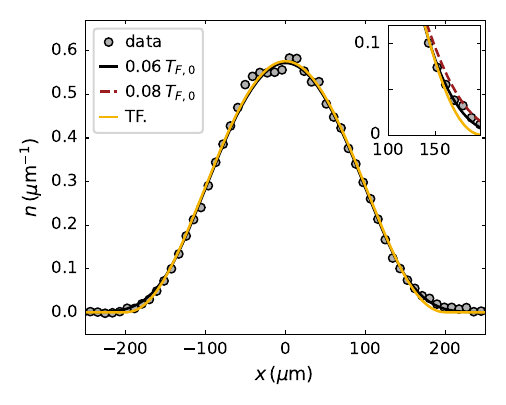}
    \caption{
    {\textbf{Zero temperature regime.}
    Integrated density profile after hydrodynamic time-of-flight expansion of our coldest sample. We fit a temperature of $T/\TFZ=0.06^{0.02}_{-0.06}\,$. }
    \label{fig:Temp_Hydro}
    }
\end{figure}

We start by preparing the degenerate mixture of  $\up$ and~$\dn$ atoms in the optical dipole trap at $1230\,\text{G}$, which we then transfer into the optical tweezer. To obtain samples  close to zero temperature, we evaporate in the tweezer and set the final atom number by using our spilling technique~\cite{Serwane_2011}. To obtain samples at higher temperatures the evaporation is shortened and eventually omitted. After reaching the desired atom number and temperature, we ramp the magnetic field to the Feshbach resonance and initiate the losses  by raising the intensity of the optical tweezer and thus increasing the sample density. The aspect ratio of our trap in the many-body sample is $\eta=\omega_{x,y}/\omega_z=8.8$, except for the $N\approx220$ data set (in the $\ket{1}\!\ket{3}$ mixture) where $\eta=6.8$.

For the near-zero temperature point we measure the reduced temperature by expanding the gas at unitarity and fitting the density profile after time-of-flight, assuming a hydrodynamic expansion~\cite{Pitaevskii_2016} and the known equation of state~\cite{Ku_Science2012}. In Fig.~\ref{fig:Temp_Hydro}, we show the doubly integrated density profile after time-of-flight of our coldest sample at $T/\TFZ=0.06^{+0.02}_{-0.06}$. The error corresponds to the $68\,\%$ confidence interval using a $\chi^2$ test. 

For the finite-temperature measurements, we determine the temperature of the sample by ramping adiabatically to $1060\,\mathrm{G}$ where the samples are weakly interacting ($1/k_\text{F}a\approx -9$) and expand ballistically. This is justified because we work at $T/\TFZ>0.5$, where changing interactions from unitary to ideal Fermi gas at constant entropy leads to negligible changes in $T/\TFZ$~\cite{Ku_Science2012}. Using the ideal Fermi gas equation of state and an independent measurement of the atom number allows us to extract the reduced temperatures $T/\TFZ$ at the center of the trap.

\subsection{Systematics in the many body sample}

In this subsection, we analyze various sources of systematic errors in our determination of the three-body contact.
The subsection is divided into four parts. In the first part, we show that our low-temperature data do not indicate any significant systematic finite-size or finite-range corrections to our determination of $\xi_3$ and $s$.
To strengthen these conclusions, we present two additional checks: In the second part, we estimate the corrections coming from the $\ell=0$ sector, and in the third part, we discuss finite-size corrections.
Two-body losses are discussed in the last part.

\begin{figure}
    \centering
	\includegraphics{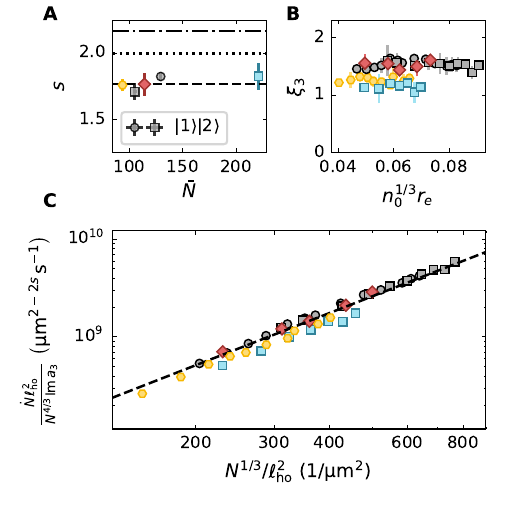}
    \caption{
    {
    \textbf{Universality of the three-body contact in the many-body samples.}
   Gray: $\ket{1}\!\ket{2}$ mixture.
    Other colors: 
 $\ket{1}\!\ket{3}$ mixture, with three different average initial atom numbers $\bar{N}$ identified in panel \textbf{A}. 
    (\textbf{A}) The extracted value of $s$ in all four data sets agrees
    with the theoretical value $s=\svalue$ (dashed line). The $s$-values corresponding to three fermions with zero angular momentum ($s= 2.166$, dashed-dotted line) or to three uncorrelated particles ($s=2$, dotted line) are not within the errorbars.
    (\textbf{B}) The values of
    $\xi_3$ extracted from every point in \textbf{C} do not depend on the 
    ratio between effective range $r_e\approx 4.6\,\text{nm}$ and interparticle spacing $n_0^{-1/3}$.
    (\textbf{C})~All data sets collapse within error bars onto a single line, in agreement with Eq.~(\ref{eq:Y=sX+cst}). Fixing the slope to the theoretical value $s=1.773$ and fitting the intercept using all data sets yields the black dashed line. 
    \label{fig:zeta3_all}
    }}
\end{figure}

{\it Universality of zero-temperature data.}
We begin by testing the universal character of our measurements of $\xi_3$ and $s$ in the zero-temperature limit. In addition to the measurements for the $\ket{1}\!\ket{2}$ mixture at different $\lho$ ({\it i.e.} different mean trap frequencies) presented in Fig.~\ref{fig:manybody}, we also present measurements for the $\ket{1}\!\ket{3}$ mixture at different $\lho$ and for three different mean initial atom numbers $\bar{N}$, hence a total of four data sets. We rewrite Eq.~(\ref{eq:atomloss_zeroT_final}) as 
\begin{equation}
    Y = s \, X + \ln\left(\xi_3 \, \frac{\hbar}{m}\, \alpha \right)
    \label{eq:Y=sX+cst}
\end{equation}
where $Y=\ln(\frac{\dot{N}\,\lho^2}{N^{4/3}\,{\rm Im}\,a_3})$ and $X=\ln(\frac{N^{1/3}}{\lho^2})$. In Fig.~\ref{fig:zeta3_all}\textbf{A} we show the scaling exponent $s$ obtained from the slope of a linear fit for each data set. All determined exponents agree within errorbars with the theoretical expectation $s=\svalue$, which is shown by the dashed line. On the contrary, the experimental data allow us to exclude the scaling exponent $s_{\ell=0}=2.166$ corresponding to three fermions at unitarity with angular momentum $\ell=0$,  as well as the value $s=2$ corresponding to three uncorrelated particles.

In what follows we fix $s$ to its theoretical value 1.773. We then obtain a value of $\xi_3$ for each data point $(X,Y)$ using Eq.~(\ref{eq:Y=sX+cst}). In Fig.~\ref{fig:zeta3_all}\textbf{B}, we plot the resulting values of $\xi_3$ as a function of the parameter $n_0^{1/3}r_e$, {\it i.e}, the ratio between the effective range $r_e$ and the interparticle distance at the trap center $n_0^{-1/3}$. The data do not reveal any systematic drift as a function of $n_0^{1/3}r_e$, which suggests that they are close to the universal zero-range limit $n_0^{1/3}r_e\to0$. The differences between the data sets neither exceed the provided error bars of $\xi_3=\SI{1.5(2)}{}$ nor show a monotonic dependence on the atom number.

Finally, the data collapse of $Y$ {\it vs.} $X$ is illustrated in Fig.~\ref{fig:zeta3_all}\textbf{C}. Fitting all the data by a single line of slope $s=\svalue$ yields the solid black line, corresponding to $\xi_3=1.3(2)$. Overall, the data in Fig.~\ref{fig:zeta3_all} indicate that our determined values of $\xi_3$ and $s$ do not suffer from systematic effects depending on the atom number or density.

{\it Correction from the $\ell=0$ sector.} We now estimate the subleading correction to the three-body loss coming from the $\ell=0$ channel of the three-body problem~\cite{Werner_Comptes_Rendus,LeyronasWerner2}. We expect this to be the leading-order range-correction to Eq.~(\ref{eq:loss}). Within the zero-range model,  in the limit $R\to0$ where particles 1, 2 and 3 approach each other, the dependence of the $N$-body wavefunction on the relative coordinates of particles 1,2,3 is given by a linear combination of solutions $\propto R^{s_\ell-2}$ of the free-space zero-energy three-body problem with angular momentum quantum number $\ell$. As a result, the mean number of triplets of particles with hyperradius $R<\epsilon$ has the next-to-leading order expansion 
$$N_3(\epsilon) 
\ \underset{\epsilon\to0}{=} \ C_3\ \epsilon^{2s+2}
\ + \
\tilde{C}_3\ \epsilon^{2\tilde{s}+2}
\ + \ \ldots ,$$ where $s=s_{\ell=1}=1.773$, $\tilde{s}=s_{\ell=0}=2.166$, and $\tilde{C}_3$ is by definition the $\ell=0$ three-body contact. $\tilde{C}_3$ is the sum of two contributions coming from each spin configuration, $\tilde{C}_3=\tilde{C}_3^{\uud}+\tilde{C}_3^{\ddu}$. The three-body loss rate $\Gamma_3$ has a leading contribution $\gamma_3$, coming from the $\ell=1$ sector, given by Eq.~(\ref{eq:loss}) of the main text, and a subleading contribution, coming from the $\ell=0$ sector, given by~\footnote{
Compared to Refs.~\cite{Werner_Comptes_Rendus,LeyronasWerner2}, due to differing conventions,
$\tilde{C}_3$
and ${\rm Im}\,\tilde{a}_3$
are respectively multiplied by 
$2^{\tilde{s}+1}$
and~$1/2^{\tilde{s}}$.}
\begin{equation}
\tilde{\gamma}_3 \, = \, -  \,
4\,\tilde{s} (\tilde{s}+1)   \, 
\frac{\hbar}{m} \,  
\pig( \tilde{C}_3^{\uud} \ {\rm Im}\,\tilde{a}_3^{\uud} +  \, \tilde{C}_3^{\ddu} \ {\rm Im}\,\tilde{a}_3^{\ddu} \, \pig)\,.
\label{eq:loss_l0}
\end{equation}
Here, $\tilde{a}_3^{\sigma}$ is the $\ell=0$ three-body parameter, whose imaginary part quantifies the probability to produce a deeply bound dimer in an inelastic collision between three atoms with orbital angular momentum $\ell=0$ and spin configuration $\sigma$ in free space at vanishing energy~\footnote{The explicit definition of $\tilde{a}_3^{\sigma}$ is obtained
by transposing 
the definition of $a_3^\sigma$
from $\ell=1$ to $\ell=0$.
More specifically, 
Eq.~(\ref{eq:def_a3}) is replaced by
$( \langle \rr_1 , \rr_2 , \rr_3 | \otimes \langle \sigma | ) |\tilde{\Psi}_{\sigma}\rangle \ 
    \simeq \ \left( R^s - \tilde{a}_3^{\sigma,\md}/R^s \right) R^{-2} \, \tilde{\phi}(\Oo)$
    for $R\to\infty$,
where the wavefunctions $\tilde{\Psi}_\sigma$
and $\tilde{\phi}(\Oo)$ have angular momentum  $\ell=0$.}.
To determine
${\rm Im} \,\tilde{a}_3^{\sigma}$ for the mixture ${\dn\up\,=\!\ket{1}\!\ket{3}}$,  we prepare three atoms in the {\it even-parity} ground state of the optical tweezer, in the spin configuration $\sigma=\,\up\up\dn$ or $\up\dn\dn$\,, and we measure the three-body loss rate $\Gamma_3(\sigma)$. For these even-parity states, we have $C_3=0$. Hence the $\ell=1$ contribution to the three-body loss rate vanishes, so that the $\ell=0$ contribution Eq.~(\ref{eq:loss_l0}) becomes the dominant one,
\begin{equation}
\Gamma_3(\sigma)  \ = \ 
-\, 4 \, \tilde{s} 
\, (\tilde{s}+1) \, 
\frac{\hbar}{m} \ 
\tilde{C}_3(N=3)  \ \, {\rm Im} \, \tilde{a}_3^{\sigma} \,.
\label{eq:Gamma3_sigma_l0}
\end{equation}
Our three-body zero-range computation yields the value of
$\tilde{C}_3(N=3)$ given in Eq.~(\ref{eq:C3_l0_N3}).
We measure
\begin{align}
  \Gamma_3(\up\up\dn) \  &< \  5.5(3) \ {\rm s}^{-1}
  \label{eq:Gamma3_uud_even}
  \\
  \Gamma_3(\up\dn\dn) \  &< \  4.5(4) \ {\rm s}^{-1}
  \label{eq:Gamma3_udd_even}
\end{align}
These are only upper bounds because the heating rate Eq.~(\ref{eq:gamma1})
is not negligible for these slowly-decaying even-parity states.
Combining Eqs.~(\ref{eq:Gamma3_sigma_l0}, \ref{eq:Gamma3_uud_even}, \ref{eq:Gamma3_udd_even}, \ref{eq:C3_l0_N3}) yields the bound
$|{\rm Im} \, \tilde{a}_3| \lesssim 1.1 \times 10^{-37}
{\rm m}^{2\tilde{s}}$
for the parameter ${\rm Im} \, \tilde{a}_3 =  ({\rm Im} \,\tilde{a}_3^{\uud} + \, {\rm Im} \,\tilde{a}_3^{\ddu})/2$\,. Under the assumption that this upper bound on $|{\rm Im} \, \tilde{a}_3|$ also holds for the mixture  ${\dn\up\,=\!\ket{1}\!\ket{2}}$, we can deduce an upper bound on $\tilde{\gamma}_3$ for our many-body experiments in the non-degenerate regime. This assumption is plausible given that for the $\ket{1}\!\ket{3}$ mixture, $|{\rm Im}\,a_3|$ is 5.6 times larger than for the $\ket{1}\!\ket{2}$ mixture, see Eqs.~(\ref{eq:Im_a3_values}) and (\ref{eq:Im_a3_values_13}).
The virial expansion gives~\cite{LeyronasWerner2} $\tilde{C}_3 / \mathcal{V} \simeq n^3 (m k_B T/\hbar^2)^{\tilde{s}-2} \, 3^{3/2}\pi^3 \,2^{-\tilde{s}} / \,\Gamma(\tilde{s}+2)$, which yields for the trapped gas
\begin{equation}
\frac{\tilde{\gamma}_3}{\gamma_3} \ = \  \ \frac{\tilde{s} (\tilde{s}+1)
\,\Gamma(s+2)}{3 s (s+1)
\,\Gamma(\tilde{s}+2)}  \left(\frac{m k_B T}{\hbar^2} \right)^{\tilde{s}-s} \, \frac{{\rm Im} \, \tilde{a}_3}{{\rm Im} \, a_3}\,.
\end{equation} 
Given that our highest temperature is  $\SI{165}{\micro K}$,
we get
$\tilde{\gamma}_3/\gamma_3\lesssim
0.17$.
We conclude that the $\ell=0$ correction to 
the three-body loss rate, and thus to 
our determination of $\bar{\xi}_3$,
is at most 17\,\% in the non-degenerate regime.

{\it Corrections to the LDA.}
We turn to finite-$N$ corrections, {\it i.e.}, corrections to the LDA. 
Computing the correction to the LDA result for $C_3$ at unitarity is beyond the scope of this work, but we obtain order-of-magnitude estimates by simplifying the problem in two different ways.

First, we consider the case of non-interacting fermions, where $C_3$ can be computed exactly.
We define $C_3$ in non-interacting case through the expression $N_3(\epsilon)\sim C_3 \,\epsilon^8$ for the mean number of triplets of hyperradius $R<\epsilon$ in the limit $\epsilon\to0$.
To compute $C_3$ for $N$ non-interacting fermions, we use Wick's theorem, together with the expression
$\langle \hat{\psi}_\sigma^\dagger(\mathbf{r}_1) \hat{\psi}_\sigma(\mathbf{r}_2) \rangle = \sum_{i=1}^{N/2} \psi_i^*(\mathbf{r}_1) \psi_i(\mathbf{r}_2)$
of the first order coherence function in terms of the occupied single-particle eigenstates $\psi_i$, assuming a fully filled shell.
We find that the LDA result exceeds the exact result by $\approx 14\%$ for 
an aspect ratio $\eta=\omega_{x,y}/\omega_z=9$
and $N\approx 100$ and by $7\%$ for $\eta=7$ and $N=200$, which correspond to the parameters used in our zero-temperature measurements.

Second, we consider the correction to the LDA result for the ground-state energy of the unitary gas, whose bulk expansion was recently computed in the limit where the number of flavors $N_{\rm f}$ and the number of fermions per flavor $q=N/N_{\rm f}$ are both large:
The expansion of the bulk contribution to the grand-potential in powers of the small parameter $\epsilon=\hbar\omega_{\rm ho}/2\mu$ terminates after three terms,
$\Omega/N_{\rm f}\mu=a_0\epsilon^{-3} + a_1\epsilon^{-1}+a_2\epsilon$~\cite{LeborgneAndreev}.
Thus $q=-4a_0\epsilon^{-3} - 2a_1\epsilon^{-1}$, which yields for the energy 
$E=\Omega+\mu N$
a correction to the LDA value of 
$17\%$ for $\eta=9$ and $q=100$, and
$8\%$ for $\eta=7$ and $q=200$~\cite{LeBorgnePrivate}.

Based on these two complementary computations, we can estimate that 
{\it (i)}
the correction to the LDA is $\lesssim20\%$ for our parameters, 
and {\it (ii)} going from
$(\eta=9,N=100)$ to $(\eta=7,N=200)$ decreases the correction by a factor $\simeq 2$, so that if large corrections were present, they would be visible in our data.

{\it Two-body losses.} In the $\ket{1}\!\ket{2}$ mixture, the only two-body decay channel is
$\ket{1}\!\ket{2} \rightarrow \ket{1}\!\ket{1}$. This is a dipolar relaxation process, {\it i.e.}, it does not conserve the total magnetic quantum number, and is thus forbidden if dipolar interaction is neglected. Moreover, it can only occur for incoming orbital angular momentum $L\geq1$, due to the selection rule $\Delta L=0, 2$ combined with fermionic antisymmetry of the final state.
We thus expect two-body losses to be negligible on experimental timescales.

In the $\ket{1}\!\ket{3}$ mixture, that we used to check the universality of $\xi_3$ at low temperature,
the situation is different, due to the
spin-relaxation process
$\ket{1}\!\ket{3} \rightarrow \ket{2}\!\ket{2}$
that conserves the total magnetic quantum number.
By fermionic antisymmetry, this process is forbidden for $s$~waves, so we consider $p$~waves.
The rate of such a $p$ wave two-body process scales as a microsopic length to the power three, {\rm i.e.} $\lvdw^3$ in a naive estimate.
{\it A priori}, this might dominate over the three-body loss rate $\gamma_3\propto\lvdw^{2s}=\lvdw^{3.55}$.
To check this, we perform coupled-channel computations of the inelastic $p$-wave scattering process between two $^6{\rm Li}$ atoms in states $\ket{1}$ and $\ket{3}$.
Let $f_k$ be the corresponding $p$-wave scattering amplitude.
It proves convenient to introduce
an inelastic energy-dependent $p$-wave scattering volume
$\mathcal{V}_i(k)=({\rm Im} f_k - k |f_k|^2)/k^2=\sigma_r^{(\ell=1)}/12\pi k$
with $\sigma_r^{(\ell=1)}$ the $p$-wave contribution to the reaction cross-section~\cite{LandauLifschitzQM}
(note that $\mathcal{V}_i(0)$ equals minus the imaginary part of the $p$-wave scattering volume).
For a non-degenerate balanced gas of density $n$ in states $\ket{1}$ and $\ket{3}$,
the virial expansion yields a two-body decay $-\dot{n}=L_2\,n^2$
where $L_2=18 \pi k_B T \,\Bar{\Vr}_i/ \hbar$
with
$\Bar{\Vr}_i=\frac{8}{3\sqrt{\pi}}\int_0^\infty du\, u^4 e^{-u^2} \mathcal{V}_i(u k_T)$
the thermal average of $\mathcal{V}_i(k)$
and $k_T=\sqrt{m k_B T}/\hbar$ the thermal wavevector~\cite{Luo_L2_pwave2024}.
At the $\ket{1}\!\ket{3}$ Feshbach resonance ($B
\approx\SI{690}{G}$), we obtain $\mathcal{V}_i(0)=0.0039\,a_0^3$, which is $\sim10^7$ times smaller than the naive dimensional estimate $\lvdw^3$
(and $\sim 3\times 10^8$ times smaller than the maximal value of $\mathcal{V}_i(0)$ {\it vs.} $B$, reached at $B\approx\SI{225}{G}$, where two-body losses were studied experimentally~\cite{Luo_L2_pwave2024}).
At $T=\SI{165}{\micro K}$, we obtain $\Bar{\Vr}_i=0.015 \,a_0^3$,
and for $n_0= \SI{4000}{\micro m^{-3}}$
(our maximal peak density for the $\ket{1}\!\ket{3}$ mixture),
the resulting two-body loss rate for the trapped gas is $-\dot{N}/N=L_2 n_0 / 2^{3/2}=\SI{0.004}{s^{-1}}$, completely negligible on our experimental timescales.
Given that $L_2\propto T\,\Bar{\Vr}_i$ and $\Bar{\Vr}_i$ is an increasing function of~$T$,
two-body losses are likely to remain negligible in the degenerate regime. This is confirmed by our data for the $\ket{1}\!\ket{3}$ mixture, which yield a scaling exponent $s$ compatible with the theoretical value $\svalue$ for three-body losses and excluding the value 1.5 expected if the $p$-wave two-body losses would dominate, and a value of $\xi_3$ in agreement with the one obtained with the $\ket{1}\!\ket{2}$ mixture (see Fig.~\ref{fig:zeta3_all}A and B).

\section{Computations for three trapped fermions}

In this section, we describe our computations for three interacting fermions in an anisotropic trap~\footnote{For more details, see K.~Oi, S.~Endo, D.~Blume, and F.~Werner, 
Three-body contact of three trapped fermionic atoms at unitarity,
{\it in preparation}.}.
We use an original approach described in the first subsection, as well as two established methods described in the second subsection. Our results, including cross-checks between the three methods, are presented in the last subsection.

The computations are performed in a cigar-shaped harmonic trapping potential
Eq.~(\ref{eq:U(r)})
with the experimental aspect ratio
$\omega_x/\omega_z = \omega_y/\omega_z = 1.192/0.176 = 6.772727$.

Let $P(R)$ be the probability distribution of the hyperradius.
Then the mean number of triplets of hyperradius $R<\epsilon$ is 
$N_3(\epsilon)=\int_0^\epsilon P(R)\,dR$.
By definition of $C_3$, we have $N_3(\epsilon)\sim C_3 \,\epsilon^{2s+2}$ for $\epsilon\to0$, and thus the function
\begin{equation}
c_3(R) \ = \ \frac{P(R)}{(2s+2) R^{2s+1}}
\label{eq:def_C3R}
\end{equation}
tends to $C_3$ for $R\to0$.

\subsection{Isotropic eigenbasis expansion method}
In order to compute $C_3$ with high precision at unitarity, we develop an original approach
based on the analytical solution of the unitary three-body problem in an isotropic trap.
We compute the matrix elements of the anisotropic hamiltonian in the eigenbasis of the isotropic problem, and numerically diagonalize the resulting hamiltonian.
\subsubsection{Zero-range model}
Without loss of generality, we can consider that particles 1 and 3 have spin $\up$ while particle 2 has spin $\dn$\,, so that
the orbital wavefunction
$\Psi(\rr_1,\rr_2,\rr_3)$
is antisymmetric under exchange of $\rr_1$ with $\rr_3$
(the full wavefunction is then
$\hat{A} (\ket{\up\up\dn}\otimes\ket{\Psi})$ where $\hat{A}$ antisymmetrizes w.r.t. all particles).
Let $r=r_{12}$ and $r'=r_{23}$ be the two distances between opposite-spin particles.
The zero-range model is defined by
the stationary Schr\"odinger equation
$\sum_{i=1}^3 \big[ - \frac{\hbar^2}{2m} \, \Delta_{\rr_i} + U(\rr_i) \big] \, \Psi=E_{\rm tot} \, \Psi$
when $r$ and $r'$ are non-zero, together with the Wigner-Bethe-Peierls contact condition $\partial_r(r\,\Psi)/(r\,\Psi)\to-1/a$ for $r\to0$. The other contact condition, for $r'\to0$, is automatically satisfied by antisymmetry of $\Psi$.

The relative positions are conveniently parameterized by the Jacobi coordinates
$\rr  =  \rr_2 - \rr_1$ and $\rrho = ( 2\, \rr_3 -\rr_1-\rr_2)/\sqrt{3}$.
The Cartesian coordinates  of $\rr$ and $\rrho$ will be denoted by $(r_x,r_y,r_z)$ and $(\rho_x,\rho_y,\rho_z)$.
Let \,$\hat{P}_{13}$\, be the operator exchanging particles 1 and 3, {\it i.e.},
$(\hat{P}_{13}\, f)(\rr,\rrho) = f(\rr',\rrho')$
with  $\rr' = (\rr - \sqrt{3} \,\rrho)/2$ and $\rrho' = - (\sqrt{3}\, \rr +  \rrho)/2$.

After separation of the center-of-mass,
the relative motion is described by a wavefunction $\psi(\rr,\rrho)$ and an energy~$E$.
They solve
$H\psi=E\,\psi$ 
(when $r$ and $r'$ are non-zero)
with
\begin{equation}
H = 
  -\frac{\hbar^2}{m} 
  \left( \Delta_{\rr}
  +
  \Delta_{\rrho}
  \right)
   +  \frac{m}{4} 
  \sum_{j\in\{x,y,z\}}
 \omega_j^2  \left(r_j^2+\rho_j^2\right),
\nonumber
\end{equation}
 together with the contact condition
\begin{equation}
\frac{\partial_r(r\psi)}{r\psi}
\ \underset{r\to0}{\longrightarrow}  \
-\,\frac{1}{a}
\label{eq:CC}
\end{equation}
and the antisymmetry condition $\hat{P}_{13}\, \psi = - \psi$.

We define the scalar product $\la \psi_1 | \psi_2 \ra  = \int d^3r \, d^3\rho \ \psi_1(\rr,\rrho)^* \, \psi_2(\rr,\rrho)$, and we use the normalization condition $\la \psi | \psi \ra \ = \ 8/(3\sqrt{3})$ coming from the Jacobian appearing when changing to Jacobi coordinates.

\subsubsection{The anisotropic problem in the isotropic eigenbasis}

The hamiltonian corresponding to an isotropic trap of frequency $\omega$ is
$$
  \mathcal{H} \ = \ 
  - \frac{\hbar^2}{m} 
  \left( \, \Delta_{\rr}
  +
  \Delta_{\rrho}
  \right)
  \ + \ \frac{m\omega^2}{4}  \left(r^2+\rho^2\right).
  $$
The wavefunctions $\psi_\nu$ and eigenenergies
$\mathcal{E}_\nu$ in the isotropic trap satisfy
$\mathcal{H}\, \psi_\nu =  \mathcal{E}_\nu \psi_\nu$
together with the contact condition Eq.~(\ref{eq:CC}). Since $\mathcal{H}$ is self-adjoint, we have the closure relation
$\sum_\nu \, |\psi_{\nu}\rangle \, \langle \psi_\nu|
    \, = \, 8/(3\sqrt{3})$\,.

Let $\Psi_{\gamma}$ and $E_{\gamma}$ denote the energies and wavefunctions in the anisotropic trap. They satisfy the Schr\"odinger equation $H \,\Psi_\gamma  =  E_\gamma \, \Psi_\gamma$ together with the contact condition Eq.~(\ref{eq:CC}). Using the above closure relation, we expand the anisotropic eigenstates in the isotropic eigenbasis,
\be
|\Psi_\gamma\ra \ = \ \sum_\nu \ c_{\nu}^{(\gamma)} \ | \psi_{\nu} \ra
\label{eq:psi_expan}
\ee
with \,$c_{\nu}^{(\gamma)} =  (3\sqrt{3}/8) \, \la \psi_\nu | \Psi_\gamma\ra$\,.
The Schr\"odinger equation in the anisotropic trap then 
yields $\sum_{\nu'} \ H_{\nu,\nu'} \, c_{\nu'}^{(\gamma)} \ = \ E_\gamma \ c_{\nu}^{(\gamma)}$ where $H_{\nu,\nu'} \, := \, (3\sqrt{3}/8) \, \la\psi_\nu | H | \psi_{\nu'} \ra$\,. Setting
\begin{equation}
V  :=  H - \mathcal{H} \, = \, \frac{m}{4}   \sum_{j\in\{x,y,z\}}
\ (\omega_j^2 \ - \ \omega^2) \ \left(r_j^2+\rho_j^2\right),
\nonumber
\end{equation}
we have
$H_{\nu,\nu'}  =  \mathcal{E}_\nu \, \delta_{\nu,\nu'}  +  (3\sqrt{3}/8) \, \la\psi_\nu | V | \psi_{\nu'} \ra$\,.
Our main task is to compute the matrix elements
$\la\psi_\nu | V | \psi_{\nu'} \ra$. Then, diagonalizing numerically the matrix $H_{\nu,\nu'}$
will yield its
eigenvalues $E_\gamma$
and eigenvectors
$c_{\nu}^{(\gamma)}$.

\subsubsection{Solution in the isotropic trap}

Restricting to $a=\infty$, the isotropic case is exactly solvable~\cite{Efimov,Werner_2006}. The problem is separable in hyperspherical coordinates:
\begin{equation}
\psi_\nu(\RR) 
\ = \ \frac{F_\nu(R)}{R^2} \ 
\phi_\nu(\Oo),
\label{eq:psi_F_phi}
\end{equation}
where
$\RR \ = \ (\rr,\rrho) / \sqrt{2}$
is a six-dimensional vector, whose norm
$R 
= \sqrt{(r^2+\rho^2)/2}$
is the hyperradius, and whose direction
\be
\Oo = \RR / R
\label{eq:def_Oo}
\ee
can be parameterized by five hyperangles.

There are two types of eigenstates, laughlinian and interacting states.
The laughlinian states are such that 
$\psi_\nu$ vanishes when any pair of particles are at the same point;
they are common eigenstates of the interacting and non-interacting problems.
The interacting states are such that
$\psi_\nu$
diverges as $1/r$ when $r\to0$.

We label the eigenstates by the multi-index $\nu = (\ell,\md,q,p)$, where $\ell$ and $\md$ are the total angular momentum quantum numbers ($\ell\in\mathbb{N}$ and $-\ell\leq\md\leq\ell$\,), 
$q\in\mathbb{N}$,
and $p$ is a multi-index defined as follows.
For interacting states,
$p = ({\rm I},n)$,
where the symbol ${\rm I}$ stands for interacting,
and $n\in\mathbb{N}$.
For laughlinian states,
$p \ = \ ({\rm L},\s, k)$,
where ${\rm L}$ stands for laughlinian,
$\s\geq3$ is an integer, and $k\in [| \, 1, d_{\rm L}(\s,\ell) \, |]$ labels the $d_{\rm L}(\s,\ell)$ laughlinian states with the same $(\ell,\md,\s)$.

The hyperangular wavefunctions $\phi_\nu(\Oo)$ are the eigenvectors of a hyperangular problem. The corresponding eigenvalues are $s_\nu^2$\, with $s_\nu$ real positive.
The problem being self-adjoint, we can impose ${(\phi_\nu|\phi_{\nu'})=\delta_{\nu,\nu'}}$, with the hyperangular scalar product $(\phi_1|\phi_2):=\int d^5\Omega \,\phi_1^*(\Oo) \phi_2(\Oo)$, and $d^5\Omega$ defined by $d^6\!R = d^5\Omega\, R^5 dR$.

For interacting states~\cite{Efimov,Werner_2006,HuLiuDrummondPRA}, $s_\nu=s_{\ell,n}$ where $s_{\ell,0}<s_{\ell,1}<\ldots$ are the solutions of the equation
$\sqrt{3}+(-1)^\ell \frac{\Gamma\left(\frac{\ell+1+\s}{2}\right)\Gamma\left(\frac{\ell+1-\s}{2}\right)}{2^\ell\sqrt{\pi}\,\Gamma\left(\ell+\frac{3}{2}\right)}
\, _2F_1\left( \frac{\ell+1+\s}{2} \ , \ \frac{\ell+1-\s}{2} \ , \ \ell+\frac{3}{2} \ ; \ \frac{1}{4} \right) = 0$.
For ${\ell=1}$, an equivalent form of the equation is 
$[\s \cos(\s\pi/6) - \sqrt{3}\,\sin(\s\pi/6)] \, / \, [(1-\s^2)\sin(\s\pi/2)]
  = \sqrt{3}/4$, 
 and the smallest solution is $s_{\ell=1,n=0}=s=1.772724267$.
The corresponding hyperangular wavefunctions are
$\phi_\nu(\Oo)  
= \Nr_{\ell, {n}}^{(\Omega)} \,\tilde{\phi}_\nu(\Oo)$ 
where 
$\Nr_{\ell, {n}}^{(\Omega)}$ is a normalization factor,
$\tilde{\phi}_\nu(\Oo) =   (1 - \hat{P}_{13}) \ \frac{\varphi_{\ell, {n}}(\alpha)}{\sin(2\alpha)}\ Y_\ell^\md(\theta_\rho , \varphi_\rho)$,
$\alpha = {\rm arctan}(r/\rho)$,
$\theta_\rho$ and $\varphi_\rho$ are the polar and azimutal angles of $\rrho$,
and $\varphi_{\ell, {n}}(\alpha)=
\cos^{\ell+1}(\alpha)
\, _2F_1\left( \frac{\ell+1+s_{{\ell,n}}}{2},\frac{\ell+1-s_{{\ell,n}}}{2},
  \ell+\frac{3}{2};\cos^2\alpha \right)$.

For laughlinian states, $s_\nu=\s\geq3$ is an integer.
Here we need to construct explicitly the corresponding hyperangular wavefunctions. We use hyperspherical harmonics, expressed
in terms of the Jacobi coordinates
$\rr_3 - \rr_1$ and
$( 2\, \rr_2 - \rr_1-\rr_3)/\sqrt{3}$,
so that the antisymmetry condition simply means that the angular momentum quantum number corresponding to the first Jacobi coordinate is odd.
For fixed $\ell,\md$ and $\s$, the laughlinian wavefunctions
are linear combinations of the hyperspherical harmonics,
with coefficients such that the wavefunction vanishes for $r=0$.
The corresponding equation is readily solved numerically by determining the kernel of a finite matrix.

The hyperradial wavefunction $F_\nu(R)$ solves the hyperradial Schr\"odinger equation
$\left[ \frac{\hbar^2}{
2 m} \left( -\frac{d^2}{dR^2} - \frac{1}{R} \frac{d}{dR} + \frac{s_\nu^2}{R^2} \right) + \frac{1}{2}
m \omega^2 R^2 \right] F_\nu = 
\mathcal{E}_\nu F_\nu$,
which yields the spectrum
$\mathcal{E}_\nu = (s_{\nu} + 1 + 2\,q) \hbar\omega$ with $q\in\mathbb{N}$,
and the wavefunctions
$F_\nu(R) = \Nr_{s_{\nu},q}^{(R)} \tilde{F}_\nu(R)$
where
$\tilde{F}_\nu(R) = R^{s_{{\nu}}} \exp(-\frac{R^2}{
2 a_{\rm ho}^2}) L_q^{(s_{{\nu}})}\!\Big(\frac{R^2}{
a_{\rm ho}^2}\Big)$,
$a_{\rm ho} = \sqrt{\frac{\hbar}{m\omega}}$,
$L_q^{(.)}$ is a generalized Laguerre polynomial,
and $\Nr_{s_{\nu},q}^{(R)}
=\frac{1}{a_{\mathrm{ho}}^{s+1}}\sqrt{\frac{
2\, q!}{3\sqrt{3}\ \Gamma(q+s+1)}}$ is the normalization factor such that
$\{F_\nu | F_\nu\} = 
1/(3\sqrt{3})$
with the hyperradial scalar product
$\{F_1 | F_2\} := \int_0^\infty dR \,R \,F_1^*(R) F_2(R)$.

\subsubsection{Matrix elements of $V$}

We turn to the computation of the matrix elements $\la\psi_\nu | V | \psi_{\nu'} \ra$ of the trap-anisotropy in the isotropic eigenbasis.
We have
$\la\psi_\nu | V | \psi_{\nu'} \ra = 
2\,m 
\sum_{j\in\{x,y,z\}} (\omega_j^2 - \omega^2)$
$\{F_\nu| R^2 |F_{\nu\,'}\}
 (\phi_\nu| \Vr_j | \phi_{\nu\,'})$
where
$\Vr_j(\Oo) := (r_j^2 + \rho_j^2)/R^2$.
For the hyperradial matrix elements, we obtain
an analytical expression in terms of a regularized hypergeometric function,
$\{\tilde{F}_\nu| \, R^2 \, |\tilde{F}_{\nu\,'}\} \ = \
a_{\rm ho}^{s_\nu+s_{\nu'}+4}
\ (-1)^{q'+1} \
\frac{\Gamma\left(\frac{s_\nu+s_{\nu'}}{2}+2\right)
  \ \Gamma\left(\frac{s_\nu-s_{\nu'}}{2}+3\right)
  \ \Gamma(s_\nu+q+1)}
     {q! \ q'! \ (s_{\nu'}-s_\nu-4)}$
     $_3\tilde{F}_2\!\left(-q ,  \frac{s_\nu+s_{\nu'}}{2}+2 ,  \frac{s_\nu-s_{\nu'}}{2}+2  ;  2-q'+\frac{s_\nu-s_{\nu'}}{2}  ,  s_\nu+1  ;  1\right)$.

It remains to compute the hyperangular matrix elements
$(\tilde{\phi}_\nu| \Vr_j | \tilde{\phi}_{\nu\,'})$
(as well as the normalization factors 
$\Nr_{\ell, {n}}^{(\Omega)}=1/\sqrt{(\tilde{\phi}_\nu| \tilde{\phi}_\nu)}$ which we compute in a similar way).
We restrict to $j=z$ and $m=m'=0$.
Indeed, the other cases can be deduced by applying the Wigner-Eckart theorem
to the spherical tensor operator of rank~2 defined by
$T_q(\Oo) = \sin^2(\alpha) Y_2^q(\theta_r , \varphi_r) +  \cos^2(\alpha) Y_2^q(\theta_\rho , \varphi_\rho)$.
The condition $\md=\md'=0$ implies that $\phi_\nu$ and $\phi_{\nu'}$ are invariant under simultaneous rotation of the three particles around the $z$ axis, 
so that the integrand depends on
$\varphi_r$ and $\varphi_\rho$ only through
their difference $\varphi_- = \varphi_r-\varphi_\rho$.
This reduces the hyperangular integral from 5 to 4 variables.
Moreover, the case where both
$\nu$ and $\nu'$ correspond to interacting states requires special care.
The wavefunctions diverge when two particles of opposite spin coincide, {\it i.e.}, when $\alpha$ or $\alpha':={\rm arctan}(r'/\rho')$ tends to 0. The divergence for $\alpha\to0$ disappears after multiplication by
    $d^5\Omega = d\alpha  
    \, d\theta_r  \sin\theta_r \, d\varphi_r
        \, d\theta_\rho  \sin\theta_\rho  \, d\varphi_\rho
\, \sin^2(\alpha) \cos^2(\alpha)$.
To remove the divergence for $\alpha' \to0$, we
single out the divergent part, using the fact that $\alpha'=0 \Rightarrow \hat{r}=\hat{\rho}=-\hat{\rho}'$
(where $\hat{v}:={\bf v}/v$ is the unit vector parallel to ${\bf v}$), and transform it by the change of variable $\theta_r\to\alpha'$.
This yields
\begin{equation}
    \begin{split}
&( \, \tilde{\phi}_{\ell,0,n} \, | \, \Vr_z \, | \, \tilde{\phi}_{\ell',0,n'}  )
=
\frac{{\sqrt{(2\ell+1)(2\ell'+1)}}}{2} 
\, \bigg\{ \int_0^{\pi/2} d\alpha 
\\&
\int_0^\pi d\theta_r 
\sin\theta_r 
\int_0^\pi d\theta_\rho \, \sin\theta_\rho 
\int_0^\pi d\varphi_- \ \varphi_{\ell,s}(\alpha) \, P_{\ell}(u_\rho) 
\\
&\Big\{
\Vr_z\, \varphi_{\ell',s'}(\alpha) \, P_{\ell'}(u_\rho) 
 -  \frac{\sin(2\alpha)}{\sin(2\alpha')}\  \varphi_{\ell',s'}(\alpha')
\big[ \,\Vr_z \ P_{\ell'}(u'_\rho)
 \\ & -(-1)^{\ell'}\, 
 \bar{\Vr}_z
 \ P_{\ell'}(u_\rho) \,\big] \,
  \Big\}
-
(-1)^{\ell'} \,\frac{4\pi}{\sqrt{3}}\int_D d\alpha\ d\alpha' 
\,\varphi_{\ell,s}(\alpha)
\\& \varphi_{\ell',s'}(\alpha') \int_0^\pi d\theta_\rho  \,
\sin\theta_\rho \, 
P_\ell^0(\cos\theta_\rho) \, \bar{\Vr}_z \,
P_{\ell'}^0(\cos\theta_\rho)
\,\bigg\}
    \end{split}
    \label{eq:<Vz>}
\end{equation}
where $D=\{(\alpha,\alpha')\,|\,
\pi/3 \leq\alpha+\alpha'\leq
2\pi/3
\ {\rm and}\, - \pi/3
\leq\alpha-\alpha'\leq
\pi/3
\}$, 
$u_\rho=\cos\theta_\rho$\,,
$u'_\rho=- (\sqrt{3}\,u_r\sin\alpha + u_\rho \cos\alpha)/(2\cos\alpha')$,
$\Vr_z=\Vr_z(\Oo)=
2(\sin^2\alpha\,\cos^2\theta_r+\cos^2\alpha\,\cos^2\theta_\rho)$,
and $\bar{\Vr}_z=\Vr_z|_{\theta_r=\theta_\rho}=
2\cos^2\theta_\rho$.
Both integrands in Eq.~(\ref{eq:<Vz>}) are finite when $\alpha' \rightarrow 0$, and we evaluate the integrals numerically by Gauss-Legendre quadrature.

\subsubsection{$C_3$ and $c_3(R)$}

By rotational invariance around the $z$ axis, $\md$ remains a good quantum number in the anisotropic trap, and we find that the ground state has $\md=0$, so that we can restrict the sum over $\md$ to $\md=0$ in the expansion (\ref{eq:psi_expan}). 
The three-body contact in state $\ket{\Psi_\gamma}$ is thus
$C_3(\gamma) = \left| \sum_{q=0}^\infty  c_{(1,0,0,q)}^{(\gamma)}  \sqrt{C_3^{\rm iso}(q)}  \right|^2$,
where
the three-body contact in the isotropic eigenstate 
$\ket{\psi_{(1,\md,0,q)}}$
is~\cite{Werner_Comptes_Rendus}
$C_3^{\rm iso}(q) =  \frac{\Gamma(q+s+1)}{
q! \,\Gamma(s+1)\Gamma(s+2) a_{\rm ho}^{2s+2}}$.
Furthermore, the function $c_3(R)$ defined in Eq.~(\ref{eq:def_C3R}) is given by
$c_3(R) 
=
\frac{3\sqrt{3}}{16(s+1)} \, R^{-2s} \sum_{\ell,n}  \Big|
\sum_q  c_{(\ell,0,n,q)}  F_{s_{\ell,n},q}(R)
\Big|^2$.

\subsection{Other computational methods}

In addition to the method introduced above, we also use two other computational methods.
The first one is an expansion introduced by Kestner and Duan~\cite{KestnerDuan}
and generalized to anisotropic traps in Ref.~\cite{Blume3fermion_PRA2012}.
The three-body wavefunction is expanded in the form
$\Nr (1-\hat{P}_{13})\sum_i a_i \Psi(\rr; E-\epsilon_i)\psi_i(\rrho)$,
where the $\epsilon_i$'s are the energies of a particle of mass $m/2$ in the trapping potential $U(\rrho)$,
the $\psi_i(\rrho)$'s are the associated wavefunctions, 
and $\Psi(\rr;\Er)$ is the solution of
$(-\frac{\hbar^2}{m}\Delta+U)\Psi=\Er\Psi$ such that
$\Psi(\rr)\propto1/r + O(1)$ for $r\to0$ and
$\Psi(\rr)\to0$ for $r\to\infty$.
The sum includes all $i$ such that $\epsilon_i<E_{\rm cut}$, and the ansatz becomes exact in the limit where the cutoff $E_{\rm cut}\to\infty$.
We use Monte Carlo integration to compute the normalization factor $\Nr$
and to perform the hyperangular integration that yields $c_3(R)$.

Lastly, we use the stochastic variational approach.
In this method, the relative three-body wavefunction is expanded in terms of explicitly correlated Gaussian basis states of varying widths that have definite parity along the transverse and longitudinal directions~\cite{BlumeVarga_CG_RMP2013,BlumeElongated1D3D}. The non-linear variational width parameters are chosen stochastically and optimized by minimizing the energy. One uses a Gaussian two-body interaction potential $V(r) = -V_0 \, e^{-r^2/(2\,r_0^2)}$, whose matrix elements are calculated analytically. 
The depth $V_0$ is adjusted, for a given range $r_0$, so that the scattering length is infinite and there is no finite-energy two-body bound state.
The matrix elements for the observable that yield $c_3(R)$ are calculated following the techniques introduced in Refs.~\cite{StecherGreene_Method,RakshitBlume2012}.
Convergence is analyzed by monitoring the energy as well as structural properties.

\subsection{Results}

We present our results at the unitary limit obtained with the three computational methods described above,
the isotropic eigenbasis expansion (IEE),
the Kestner-Duan expansion (KDE),
and the stochastic variational approach (SVA).

{\it Energy.} We obtain the ground-state energy $E = 10.52252(8) \,\hbar\omega_z$ using the IEE.  The other two methods yield consistent values. As expected, the energy is strongly reduced compared to the non-interacting value $E_0=15.54545\,\hbar\omega_z$. To obtain the leading-order range correction $\Delta E/r_e = 1.95(4) \, \hbar\omega_z/\ell_z$, we use the slope of the SVA energy as a function of the range $r_0$, combined with the value of $r_e/r_0$ for the gaussian potential. For the RF spectrum analysis presented above,  we also performed calculations at finite scattering length, using the KDE to obtain the zero-range spectrum shown in Fig.~\ref{fig:rfspectrum},  and the SVA to evaluate finite-range corrections.

{\it Three-body contact.} For the ground state, we obtain
\begin{equation}
C_3(N=3) \ \lz^{\,2s+2} \ = \ 
3.8574(14)
    \label{eq:C3_N3_val}
\end{equation}
using the IEE method. The error bar is a conservative estimate for the systematic error coming from the finite number of isotropic eigenvectors. Specifically, we used the cutoffs $s_\nu\leq23$ and $\Er_\nu\leq34\,\hbar\omega$ (resp. $\Er_\nu\leq38\,\hbar\omega$) for $\omega=2\,\omega_z$ (resp. $\omega=4\,\omega_z$). For the ground state in the even-parity sector, we obtain
\begin{equation}
\tilde{C}_3(N=3) \ \ell_z^{\,2\tilde{s}+2} \ = \ 0.6200(17).
\label{eq:C3_l0_N3}
\end{equation}

\begin{figure}
    \centering
   \includegraphics{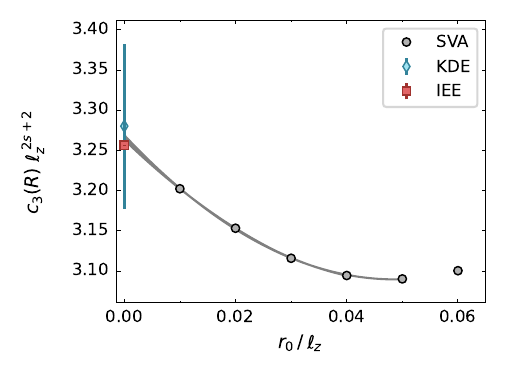}
    \caption{{\bf Hyperradial probability density for three fermions at unitarity in the anisotropic trap.}
We define $c_3(R)=P(R)/[(2s+2)R^{2s+1}]$ with $P(R)$ the hyperradial probability distribution,
so that $c_3(R)\to C_3$ for $R\to0$.
 We cross-check three computational methods by computing $c_3(R)$ at $R/\lz=0.3/\sqrt{2}$.
Results from the stochastic variational approach are shown as a function of the interaction range $r_0$ (circles).
After extrapolation to the zero-range limit (gray error band), agreement is found with
the zero-range results from the Kestner-Duan expansion (blue diamond)
and the isotropic eigenbasis expansion (red square).
    }
    \label{fig:C3(R)}
\end{figure}

{\it Hyperradial probability distribution.}
To validate the IEE approach, we compare it with  the established KDE and SVA methods. By definition, computing $C_3$ requires to take the limit $R\to0$ (for zero-range interactions),
which is challenging  
for the KDE and SVA methods.
We thus cross-check the three methods at finite $R$
by computing the quantity $c_3(R)$ defined in Eq.~(\ref{eq:def_C3R}),
and we find good agreement, see Fig.~\ref{fig:C3(R)}.

\section{Three-particle toy model}

In an attempt to describe the many-body system in a simplified way, we consider a toy model. It consists of only three particles, confined in a box whose size is on the order of the interparticle distance in the gas. The particles have non-identical spins ($\uud$ or $\ddu$) and their interactions are at the unitary limit.  The physical motivation is to describe the correlations between a particle and its two nearest neighbors, while the wall of the box mimics the effect of the $N-3$ other particles~\footnote{An analogous toy model describing two-body correlations was introduced in Ref.~\cite{PricoupenkoCastinBoxModel}}. Rather than considering three fermions in a box in three-dimensional space, we restrict the hyperradius $R$ to the region $R<R_c$, with a hard-wall boundary condition at $R=R_c$. In other words, the relative motion of the three particles is confined inside a hypersphere of radius $R_c$ in six-dimensional space.

This choice is very convenient since the corresponding three-body problem is analytically solvable. Indeed, the hyperradial wall does not break the separability between hyperradius and hyperangles, that is, Eq.~(\ref{eq:psi_F_phi}) holds. The hyperangular wavefunctions $\phi_\nu(\Oo)$ are the same ones than for the isotropic harmonic trap, see above. The hyperradial wavefunctions are now Bessel functions of the first kind, $F_\nu(R)  \propto \, J_{s_\nu}(k R)$, with $k$ such that $J_{s_\nu}(k R_c)=0$. Hence $k=u_q(s_\nu)/R_c$ where $u_0(\s)<u_1(\s)<\ldots$ are the zeros of $J_{\s}$.  The corresponding energy is $E_q(s_\nu)=\hbar^2 k^2/2m=\hbar^2u_q(s_\nu)^2/2m R_c^2$. The eigenstates with non-zero $C_3$ belong to the sector $(\ell=1,n=0)$. Using the short-distance asymptotic behavior of $J_s$ and the normalization integral $\int_0^{u_q(\s)} J_{\s}(u)^2 u \,du= u_q^2 J_{\s+1}u_q(\s)^2/2$, we get the three-body contact  $C_{3,q}=u_q(s)^{2s}/2^{2s}(s+1)\Gamma(s+1)^{2s}J_{s+1}(u_q(s))^2 R_c^{2s+2}$. At temperature $T$, the thermally averaged three-body contact is $C_3(T)=3\sum_{q=0}^\infty C_{3,q} e^{-\beta E_q(s)}/Z$ (the factor 3 comes from the 3-fold degeneracy for $\ell=1$). The partition function $Z$ is the sum of the interacting-states and laughlinian-states contributions, $Z=Z_{\rm I}+Z_{\rm L}$. For a given $\s=s_\nu$, we introduce the hyperradial partition function $z(\s)=\sum_{q=0}^\infty e^{-\beta E_q(\s)}$. We then have $Z_{\rm I}=\sum_{\ell=0}^\infty  (2\ell+1)  \sum_{n=0}^\infty  z(s_{\ell,n})$, and  $Z_{\rm L}  =  \sum_{\ell=0}^\infty (2\ell+1)\sum_{\s=3}^\infty  d_{\rm L}(\s,\ell)  z(\s)$. Numerically evaluating these sums, we obtain $C_3(T)$ which is a decreasing function of $T$ at fixed $R_c$. Thus there is no suppression of $C_3$ at low $T$ within the toy model.

\begin{figure}
    \centering
	\includegraphics[width=\columnwidth]{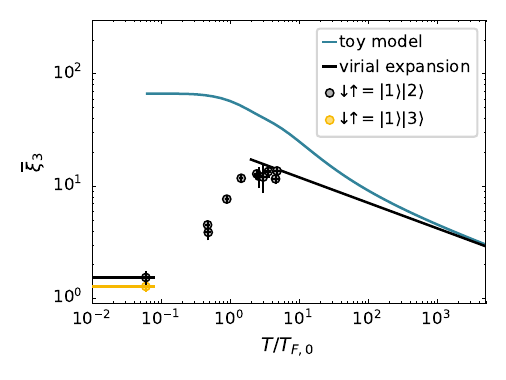}
    \caption{{\bf Comparison with a toy model.}
    Adimensionalized trap-averaged three-body contact $\Bar{\xi}_3$ {\it vs.} reduced temperature $T/T_{F,0}$ in logarithmic scale.
    The three-particle toy model (blue curve) agrees by construction with the exact virial-expansion result (black line) in the high-temperature limit.
    When lowering the temperature, the toy-model yields an enhancement, in contrast to the experimental data (circles) which feature a strong suppression.
    \label{fig:C3cavity}
    }
\end{figure}

To make a more quantitative link between the toy model and a homogeneous unitary Fermi gas of density $n$, we set $R_c=\eta\,n^{-1/3}$ with $\eta$ a dimensionless prefactor. The motivation for this choice is that the wall at $R=R_c$ mimics the effect of the other particles, which becomes significant when $R$ becomes on the order of the interparticle distance $n^{-1/3}$. Considering that the three particles occupy an effective volume $\Vr_{\rm eff}$ such that $3/\Vr_{\rm eff}=n$, we get $\xi_3=\mathcal{C}_3/n^{(2s+5)/3}$ with $\mathcal{C}_3=C_3/\Vr_{\rm eff}$, and thus $\xi_3=C_3/3 \, n^{(2s+2)/3}$. Here, since there is a single triplet of particles, $C_3$ is such that the probability that the three particles have a hyperradius $R<\epsilon$ is $\sim C_3\,\epsilon^{2s+2}$ for $\epsilon\to0$. We fix the prefactor $\eta$ by demanding that in the high-temperature limit, the toy model has the same asymptotic behavior than the unitary Fermi gas, given by the virial expansion Eq.~(\ref{eq:zeta3_virial}). This yields $\eta=2^{2/3}/[3^{3/12}\sqrt{\pi}\,\Gamma(s+1)^{(s-1)/3}]=0.599$. At $T=0$, the toy model then predicts $\xi_3=67$, in qualitative disagreement with our experimental result $\xi_3=1.5(2)$. Finally, we compute the trap-averaged adimensionalized three-body contact $\Bar{\xi}_3$ predicted by the toy model, by performing the trap-average Eq.~(\ref{eq:xi3bar_from_xi3}) using the MIT equation of state. As shown in Fig.~\ref{fig:C3cavity}, the toy model predicts an enhancement at low temperature: It fails to reproduce the low-temperature suppression that we observe experimentally. This suggests that the observed suppression is due to correlations involving more than three particles.

%

\end{document}